\documentclass[longauth]{aa} 

\usepackage{graphicx}
\usepackage{txfonts}          
\usepackage{placeins}          
\usepackage[colorlinks=true,
            citecolor=blue,
            linkcolor=blue,
            urlcolor=blue]{hyperref}

\newcommand{\gaia}{\textit{Gaia }}

\begin{document}

   \title{\textit{Gaia} Data Release 4 \\Spectroscopic characterisation of astrometric binaries via a line integral analysis of \textit{Gaia} RVS spectra}
\titlerunning{LIA Analysis of \textit{Gaia} Astrometric Binaries}

\author{
      D.~Bashi\inst{1,2,3}
      \and T.~Mazeh\inst{4}
      \and S.~Faigler\inst{4}
      \and G.~M.~Seabroke\inst{5}
      \and M.~Cropper\inst{5}
      \and C.~Dolding\inst{5}
      \and K.~Benson\inst{5}
      \and M.~Smith\inst{5}
      \and S.~Baker\inst{5}
      \and P.~Sartoretti\inst{6,7}
      \and P.~Panuzzo\inst{6,7}
      \and F.~Arenou\inst{6,7}
      \and R.~Blomme\inst{8}
      \and A.~Guerrier\inst{9}
      \and D.~Katz\inst{7}
      \and Y.~Fr\'emat\inst{8}
      \and A.~Lobel\inst{8}
      \and R.~Haigron\inst{6,7}
      \and O.~Marchal\inst{10}
      \and A.~Barbier\inst{9}
      \and C.~Babusiaux\inst{10}
      \and L.~Casamiquela\inst{7}
      \and D.~Chosson\inst{6,7}
      \and C.~Hottier\inst{6}
      \and F.~Royer\inst{7}
      \and O.~Snaith\inst{12,6}
      \and C.~Soubiran\inst{13}
      \and O.~Vanel\inst{6,7}
      \and K.~Weingrill\inst{14}
      \and D.~Teyssier\inst{15,16}
      \and N.~Brouillet\inst{13}
      \and E.~Caffau\inst{7}
      \and L.~Chemin\inst{11}
      \and H.~E.~Huckle\inst{5}
      \and J.-L.~Halbwachs\inst{11}
      \and N.~Leclerc\inst{6,7}
}

\institute{
      Astrophysics Group, Cavendish Laboratory,
      University of Cambridge, JJ Thomson Avenue,
      Cambridge CB3 0HE, UK
      \email{dolev.bashi@biu.ac.il}
      \and
      Department of Physics, Bar-Ilan University,
      Ramat Gan 5290002, Israel
      \and Institute of Astronomy, University of Cambridge, Madingley Road, Cambridge CB3 0HA, UK 
      \and
      School of Physics and Astronomy,
      Tel Aviv University, Tel Aviv 6997801, Israel
      \and
      Mullard Space Science Laboratory,
      University College London, Holmbury St Mary,
      Dorking, Surrey RH5 6NT, UK
      \and
      UNIDIA, Observatoire de Paris,
      Universit\'e PSL, CNRS,
      5 place Jules Janssen,
      92190 Meudon, France
      \and
      LIRA, Observatoire de Paris,
      Universit\'e PSL, Sorbonne Universit\'e,
      Universit\'e Paris Cit\'e,
      CY Cergy Paris Universit\'e, CNRS,
      5 place Jules Janssen,
      92190 Meudon, France
      \and
      Royal Observatory of Belgium,
      Ringlaan 3,
      1180 Brussels, Belgium
      \and
      CNES Centre Spatial de Toulouse,
      18 avenue Edouard Belin,
      31401 Toulouse Cedex 9, France
      \and
      Univ. Grenoble Alpes, CNRS, IPAG, 38000 Grenoble, France
      \and
      Observatoire Astronomique de Strasbourg,
      Universit\'e de Strasbourg, CNRS, UMR 7550,
      11 rue de l'Universit\'e,
      67000 Strasbourg, France
      \and
      School of Mathematics, Statistics and Physics,
      Newcastle University,
      Newcastle upon Tyne NE1 7RU, UK
      \and
      Laboratoire d'astrophysique de Bordeaux,
      Universit\'e de Bordeaux, CNRS,
      B18N, all\'ee Geoffroy Saint-Hilaire,
      33615 Pessac, France
      \and
      Leibniz Institute for Astrophysics Potsdam (AIP),
      An der Sternwarte 16,
      14482 Potsdam, Germany
      \and
      European Space Agency (ESA), European Space Astronomy Centre (ESAC), Camino bajo del Castillo, s/n, 28692 Villanueva de la Ca\~nada, 28692 Madrid, Spain
      \and
      Telespazio UK S.L. for European Space Agency (ESA), European Space Astronomy Centre (ESAC), Camino bajo del Castillo, s/n, 28692 Villanueva de la Ca\~nada, 28692 Madrid, Spain
}

   \date{Received 27 August 2026; accepted 17 November 2026}

\abstract
%
{\textit{Gaia} astrometry has revealed over 3.6 million binary systems, which are published in Data Release 4 (DR4). 
Complementary spectroscopic orbital solutions would further enhance the scientific value by providing independent orbital constraints and enabling more precise mass determinations.}
%
{We aim to determine the radial-velocity (RV) semi-amplitude, $K_{\rm 1}$, and the systemic velocity, $\gamma$, for many \textit{Gaia} DR4 astrometric binaries by analysing the cross-correlation functions (CCFs) between their spectra obtained with the \gaia Radial Velocity
Spectrometer (RVS) and the corresponding templates.}
%
{For a given set of astrometric orbital elements and trial values of $K_{\rm 1}$ and $\gamma$, 
the \textit{\emph{line integral analysis}} (LIA) integrates the CCF values along the predicted corresponding RV curve and finds the parameters that maximise the integral. This approach enables extraction of spectroscopic information even when individual RVS spectra are too weak to derive a stand-alone spectroscopic solution.}
%
%
{LIAs provide reliable spectroscopic parameters for over 500 000 sources, including 352\,206 astrometric-only binaries, 153\,883 of which are fainter than
$G_{\rm RVS}=12.5$; that is, more than three times the combined number of DR4 \texttt{SB1} and \texttt{AstroSpectroSB1} solutions in the same magnitude regime. 
Comparisons with independent \gaia DR4 spectroscopic solutions, where available, show good agreement. The LIA recovers the three known dormant black-hole binaries and isolates a small sample of high-mass-function systems for dedicated compact-object follow-up, demonstrating its sensitivity to dark companions even in low-contrast CCFs.  
LIA can also be used to search for low-mass and sub-stellar companions and twin binaries.}
%
%
{LIAs provide a scalable and systematic framework for the spectroscopic characterisation of \textit{Gaia} astrometric binaries. The resulting catalogue substantially enlarges the sample of binaries with measured $K_{\rm 1}$ and $\gamma$, enabling large-scale studies of binary masses, kinematics, and population properties.
}

\maketitle
\nolinenumbers
\section{Introduction}

The \gaia mission has revolutionised our understanding of binary systems through precise astrometric and spectroscopic measurements that reveal their orbital motion. In \gaia DR4 \citep{DR4_main}, the Non-Single Stars (NSS) catalogue was expanded to include more than 3.6 million astrometric orbital solutions, including roughly another 540 000 poorly constrained systems \citep{DR4_Astrometric_binaries}, representing a major increase in the number of systems with constrained astrometric motion.
However, astrometry alone does not provide a complete characterisation of a binary, as it lacks direct measurements of the radial-velocity (RV) semi-amplitude, $K_1$, and the systemic velocity, $\gamma$, the first of which is important for mass determination and for validating the orbital solution, and the latter to understand the kinematics of the system. 

The \gaia DR4 NSS catalogue contains several complementary types of orbital solution: astrometry-only solutions (\texttt{Orbital}) from the unresolved-binary pipeline, RV-only solutions (\texttt{SB1}) from the spectroscopic-binary pipeline, and astro-spectroscopic solutions (\texttt{AstroSpectroSB1}) obtained by combining the two data types. The combination pipeline primarily targets brighter sources for which sufficiently precise individual-epoch RV estimates are available. Consequently, many fainter sources or sources with low-signal-to-noise RVS spectra do not receive a standard astro-spectroscopic solution.

Purely spectroscopic \gaia binary detections \citep[e.g.][]{NSS23, Gosset25, DR4_SB2} are complementary to the astrometric solutions, but they are not equally sensitive to all systems. In particular, they can miss systems in which the spectroscopic signature is weak, diluted, or insufficiently sampled \citep[e.g.][]{Bashi22}, whereas astro-spectro solutions exploit both the astrometric orbit and the RV information. In \gaia DR3, many astrometric binaries lacked complementary spectroscopic orbital information from the \textit{Gaia} Radial Velocity Spectrometer \citep[RVS;][]{Cropper18, Katz23}. The value of independent spectroscopic follow-up for selected high-mass-function candidates from the NSS sample was highlighted by a dedicated ground-based campaign, which led to the confirmation of the first two dormant black-hole (BH) systems, \gaia BH1 \citep{BH1} and \gaia BH2 \citep{BH2}, and rejected a few other candidates as having spurious orbits \citep[see also][]{Simon_El-Badry26}.

\textit{\emph{The line integral analysis}} (LIA) addresses this gap by using the cross-correlation functions (CCFs) between the individual \textit{Gaia} RVS spectra and their corresponding reference template spectra \citep{DR4_RVS, DR4_epochRVS}. Each CCF measures the similarity between the observed spectrum and the template over a range of trial RV shifts, reaching its maximum when the shifted template best matches the observed spectrum. For given astrometric orbital elements and trial values of $K_1$ and $\gamma$, LIA integrates the CCF values along the corresponding predicted RV curve and identifies the spectroscopic parameters that maximise the summed CCF signal. By coherently combining the CCF information from all available spectra, LIA can derive the RV semi-amplitude and systemic velocity even when reliable RV estimates cannot be obtained from the individual spectra.

The broader \gaia DR4 RVS processing and its principal data products are described in a series of companion papers. \citet{DR4_RVS} provides an overview of the CU6 processing and catalogue products. The epoch spectra and radial velocities are presented by \citet{DR4_epochRVS}, and the source-level radial velocities by \citet{DR4_RV}. Additional papers describe the line-broadening velocities \citep{DR4-DPACP-242}, RVS time-series statistics \citep{DR4-DPACP-243}, emission-line sources \citep{DR4-DPACP-239}, double-lined spectroscopic binaries \citep{DR4_SB2}, and a machine-learning identification of potentially spurious radial-velocity measurements \citep{DR4-DPACP-233}.

The paper is organised as follows. Sect.~\ref{sec:method} describes the LIA methodology and its implementation in the \gaia DR4 processing pipeline. Sect.~\ref{sec:internal_cleaning} presents the internal quality filtering applied to the raw LIA solutions. Sect.~\ref{sec:catalogue_content} summarises the contents and basic properties of the published LIA catalogue.  Sect.~\ref{sec:LIA_DR4_NSS_Cut} describes the final catalogue-level reliability cuts that users may apply by cross-matching the published LIA and \gaia DR4 NSS solutions. Sect.~\ref{sec:validation} presents the spectroscopic context of the clean LIA sample and validates the method against independent \gaia DR4 solutions, and Sect.~\ref{sec:LIA_Subsamples} presents a few representative science cases of observable subsamples that can be defined directly from the catalogue quantities. We conclude with the broader scientific implications of the method in Sect.~\ref{sec:conclusions}.

\section{Methodology}
\label{sec:method}

\subsection{The line integral concept}

For a given set of astrometric orbital elements---orbital period, $P$, eccentricity, $e$, time of periastron passage, $T_0$, and argument of periastron, $\omega$, and trial values of $K_1$ and $\gamma$, 
LIA integrates the CCF values along the corresponding predicted RV curve of each spectrum and identifies the parameters that maximise the integral. 
Namely, for $N$ observed CCFs at times $t_i (i = 1...N)$, we define the averaged line integral $\mathcal{F}(K_1, \gamma)$ as
   \begin{equation}
    \label{line_int}
      \mathcal{F}(K_1, \gamma | P, e, T_0, \omega) = \frac{1}{N} \sum^{N}_{i=1} \mathrm{CCF}_i[V_i(K_1, \gamma| P, e, T_0, \omega)] \,,
   \end{equation}
where $V_i(K_1, \gamma| P, e, T_0, \omega)$ is the predicted RV at time $t_i$.
The RV $V(t)$ at time $t$ was calculated using the standard orbital formula
   \begin{equation}
      V(t) = \gamma + K_1[\cos{(\nu(t)+\omega)} + e\cdot \cos{\omega}] \,,
   \end{equation}   
where $\nu(t)$ is the true anomaly, obtained by solving Kepler's equation. 

To improve robustness, mainly in cases of low signal-to-noise ratios, we implemented a smoothing scheme:
\begin{equation}
\begin{split}
    \overline{{\mathrm{CCF}}} &= 0.5 \cdot \mathrm{CCF}(V) + 0.25 \cdot \mathrm{CCF}(V+4~ \mathrm{km~s^{-1}}) \\
    &\quad + 0.25 \cdot\mathrm{CCF}(V-4~ \mathrm{km~s^{-1}})\,.
\end{split}
\,
\end{equation} 
This weighted average reduced the impact of noise while preserving the CCF peak structure. The 4 $\mathrm{km~s^{-1}}$ offset is based on the minimal resolution of the available CCF grid.

\subsection{Implementation}

To ensure efficient convergence of the optimisation, we obtained an informed initial guess for $K_1$ and $\gamma$ using the mean astrometric parameters reported in the NSS catalogue. A 2D grid search was then performed over $K_1$ and $\gamma$. For $K_1$ we used 160 signed logarithmically spaced bins spanning $|K_1| \leq 120\,\mathrm{km\,s^{-1}}$, while for $\gamma$ we used 160 linearly spaced bins between $-500$ and $+500\,\mathrm{km\,s^{-1}}$. These bounds were adopted as broad search intervals encompassing the expected RV semi-amplitudes of astrometric binaries and the systemic velocities of typical Galactic stars.
Allowing both positive and negative values of $K_1$ is necessary because astrometry alone does not distinguish the ascending from the descending node. Equivalently, the longitude of the ascending node $\Omega$, is constrained only modulo $180^\circ$, and the transformation $\Omega \rightarrow \Omega + 180^\circ$, $\omega \rightarrow \omega + 180^\circ$ leaves the astrometric orbit unchanged while corresponding to $K_1 \rightarrow -K_1$ in the RV model. In the final output, we therefore report $|K_1|$ and adjust $\omega$ accordingly, so that published semi-amplitude is always positive by convention.

For each grid point, we calculated the predicted RV at the observation time of each spectrum and linearly interpolated the corresponding CCF at that velocity. We then summed the CCF values over all observation epochs. The grid point with the highest sum provided the common initial guess for $K_1$ and $\gamma$. Because this grid was evaluated using the mean parameters of the preliminary astrometric solution, the
computationally expensive grid search was performed only once per source and was not repeated for the individual Monte Carlo realisations.

To propagate the uncertainties in the astrometric solution, we generated $1\,000$ orbital-parameter sets by sampling from the multi-variate normal distribution defined by the means, standard deviations, and correlation matrices of the preliminary astrometric solution. For each sampled orbit, we solved Kepler's equation and applied the \emph{Nelder--Mead} simplex optimisation algorithm --- starting from the common grid-search initial guess --- to find the values of $K_1$ and $\gamma$ that maximise $\mathcal{F}$. The corresponding maximum is denoted by $\mathcal{F}_{\max}$. This procedure is equivalent to finding, for each sampled astrometric orbit, the spectroscopic RV curve that produces the highest average CCF value at the predicted epoch velocities.
During the sampling, we rejected non-elliptical orbital
realisations with $e \geq 1$ and continued drawing samples until $1\,000$ valid orbital-parameter sets had been obtained.

From the ensemble of valid Monte Carlo realisations, we calculated the median values of $P$, $e$, $T_0$, $\omega$, $i$, $K_1$, and $\gamma$, together with their median absolute
deviations (MADs); these were scaled by 1.4826 to approximate the standard deviation. The MAD provides a robust uncertainty estimate that is less sensitive to outliers than the standard deviation. We stress that the astrometric parameters $P$, $e$, $T_0$, $\omega$,
and $i$ were not optimised against the RVS CCFs. Their reported values summarise the accepted Monte Carlo draws generated from the preliminary astrometric solution. By contrast, $K_1$ and $\gamma$ were optimised against the CCFs for every sampled orbit.

\begin{figure*}
   \centering
      \includegraphics[width=6cm]{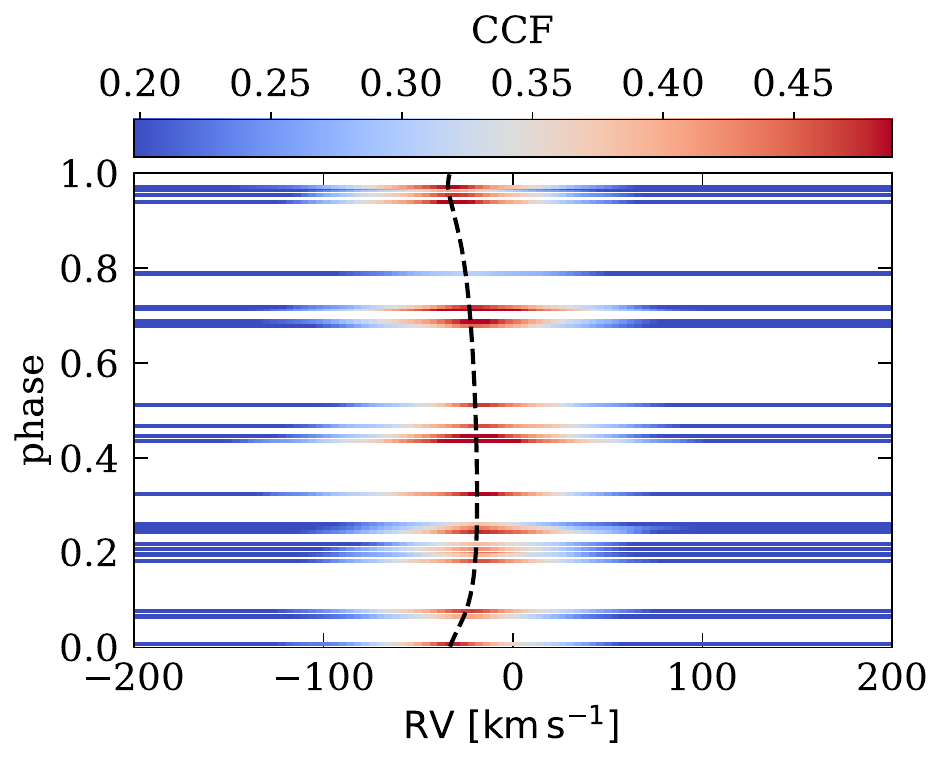}
         \includegraphics[width=6cm] {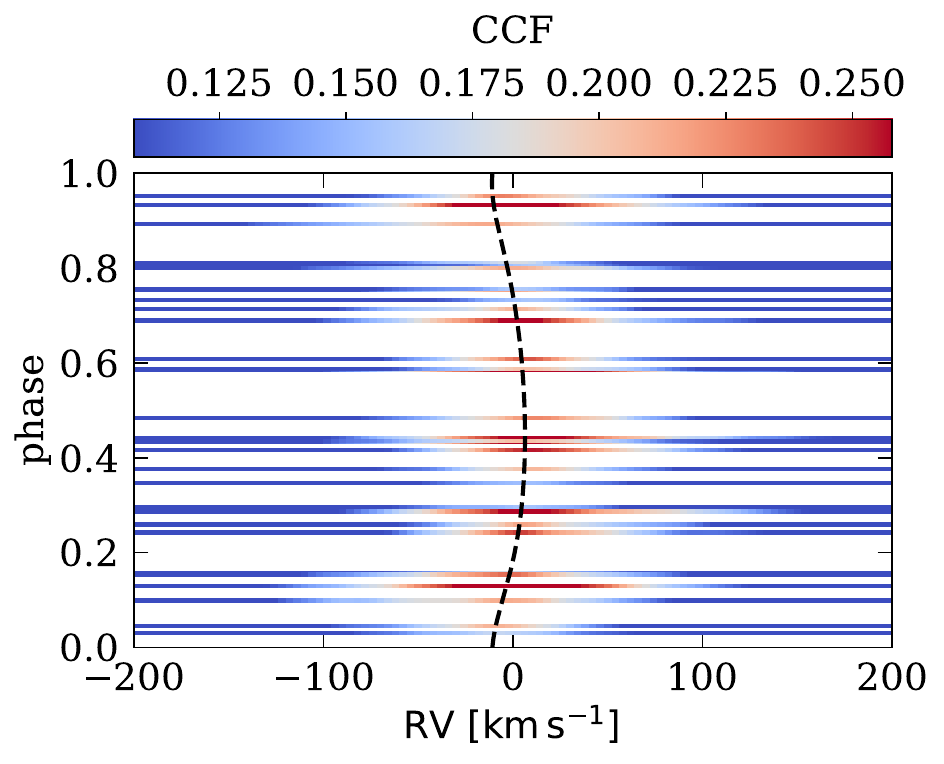}
   \includegraphics[width=6cm]{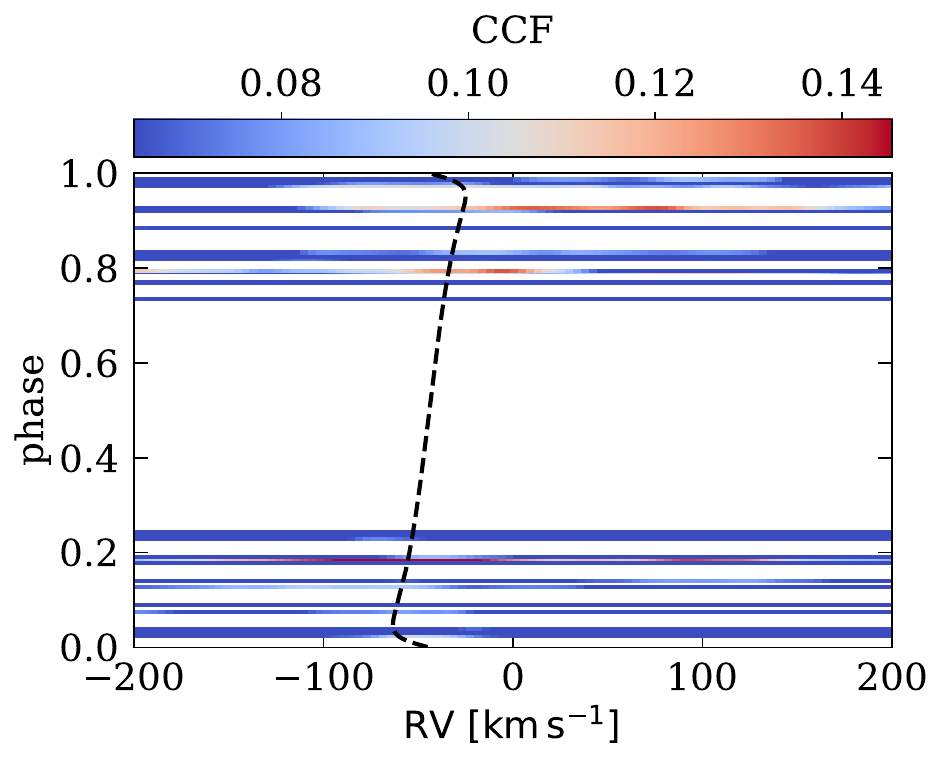}
\caption{Illustration of the LIA method for three representative \gaia sources with high (\texttt{source\_id} 220123911510053248), intermediate (3264504659146492672), and low (6234030204201390208) values of line integral $\mathcal{F_{\rm max}}$ , respectively. In each panel, the epoch CCFs are shown as horizontal strips positioned at their orbital phase and colour-coded by their CCF values. The colour scale in each panel is normalised independently to the CCF range of that source. The black dotted curve shows the best LIA RV model.}  
         \label{fig:line_integral}
   \end{figure*}

The LIA method is illustrated in Fig.~\ref{fig:line_integral} for three sources with varying CCF quality. When the optimal values of $K_1$ and $\gamma$ are found, the predicted RV curve preferentially passes through regions of high CCF values, thereby maximising the combined line integral.

%

\subsection{Uncertainty correction}

The formal LIA uncertainties derived from the Monte Carlo samples propagate the uncertainties and correlations of the astrometric parameters. However, because the observed CCFs are held fixed during this procedure, these uncertainties do not explicitly account for the limited RV information caused by the finite width and signal-to-noise ratio of the CCFs. Although LIA does not use an explicit estimate of the location of each CCF peak, this limitation affects how precisely the line integral maximum, and hence $K_1$ and $\gamma$, can be determined. We approximated this additional contribution using the empirical magnitude-dependent prescription of \citet{Katz23} (their Fig.~9 and Sect.~8)  and augmented the formal LIA uncertainty on the semi-amplitude $\sigma_{K,\mathrm{opt}}$ by incorporating an empirical magnitude-dependent RV-uncertainty term
\begin{equation}
    \sigma_{K_{\rm LIA}} = \sqrt{\sigma_{K_1,\mathrm{opt}}^{2} + F(G_{\mathrm{RVS}})^{2}}\,,
    \label{eq:lia_sigma}
\end{equation}
where $F(G_{\mathrm{RVS}})$ was modelled using their dr4 parametrisation\footnote{\url{https://www.cosmos.esa.int/web/gaia/science-performance}}, and
\begin{equation}
F(G_{\rm RVS}) =
\frac{
0.13 + 9.0\exp\!\left[0.85\left(G_{\rm RVS}-14\right)\right]
}{
\sqrt{66/34}
}
~{\rm km\,s^{-1}},
\end{equation}
where the factor $\sqrt{66/34}$ approximately rescales the
34-month DR3 precision model to the 66-month interval used here, assuming the uncertainty scales with the inverse square root of the number of observations and $G_{\mathrm{RVS}}$ is the magnitude estimated from the integration of the RVS spectra \citep{Sartoretti23, DR4_RVS}. The published field \texttt{semi\_amplitude\_primary\_error} reports
$\sigma_{K,\rm LIA}$ from Eq.~\ref{eq:lia_sigma}, including the empirical
magnitude-dependent term.
A similar correction was also made to the uncertainty in the systemic velocity to derive $\sigma_{\gamma}$.

\section{Internal quality filtering of the LIA solutions}
\label{sec:internal_cleaning}

The raw LIA processing produces solutions for a large sample of sources, including cases with poorly constrained CCF information, unstable optimisation, or implausible combinations of astrometric and spectroscopic amplitudes. In this section we therefore define the internal filtering applied to the raw LIA output. These cuts rely only on quantities available within the LIA processing itself and did not require comparison with the final published NSS catalogue. The additional catalogue-level cleaning recommended for scientific use of the published LIA table is described separately in Sect.~\ref{sec:LIA_DR4_NSS_Cut}.

\subsection{Raw LIA sample}

The LIA operational run was performed before the final \gaia DR4 NSS astrometric catalogue became available and therefore used astrometric orbits from a preliminary NSS processing run, described in Appendix~A of \citet{BH3}. The processing schedule required the LIA run to be completed before delivery of the final NSS solutions, and rerunning the computationally intensive CCF processing after their delivery was not feasible within the \gaia DR4 processing schedule. As a result, LIA processed roughly $40\%$ of the sources that are present among the astrometric binaries in the final published \gaia DR4 NSS catalogue. The published LIA catalogue should therefore be regarded as the spectroscopic characterisation of this preliminary astrometric-orbit sample. Cross-matching with the final \gaia DR4 NSS catalogue is required to identify entries whose input astrometric orbit was retained and remains consistent with the final solution (see Sect.~\ref{sec:LIA_DR4_NSS_Cut}).

The LIA operates on the epoch CCFs produced by the CU6
\texttt{RvFou} module in the single-transit analysis and multi-transit analysis (STAMTA) NSS processing mode \citep{DR4_RVS, DR4_epochRVS}. For each transit, \texttt{RvFou} cross-correlates the normalised CCD spectra against the assigned synthetic template in Fourier space. The resulting CCD-level CCFs, up to three per transit, are combined on a common velocity grid to form a single epoch CCF. The theoretical background of this algorithm is detailed in \citet{David2014}, and its implementation is described in Sect. 7.2 of \citet{Sartoretti18}. Due to the significant volume of data, the CCFs themselves are not published.

Before constructing the epoch CCFs, the wavelength grid of each CCD spectrum was corrected for the along-scan photocentre displacement predicted by the preliminary astrometric orbit \citep{Holl23}. Because the slitless-RVS wavelength calibration depends on the field angle, an unmodelled astrometric displacement can
produce an artificial wavelength shift. This correction removes that instrumental wavelength zero-point shift.

The operational run 
produced LIA solutions for a total of $1\,463\,751$ sources with \texttt{TwoBodyOrbit} astrometric solutions. Cross-matching these with an updated (later run) \gaia DR4 astrometric table and the RV solution table 
yielded a working sample of $1\,378\,401$ sources with LIA solutions and the astrometric and RVS metadata required for the internal quality analysis.

Before defining internal quality cuts, it is useful to outline the expected behaviour in the two diagnostic planes shown in the top panels of Fig.~\ref{fig:cleaning}. The LIA semi-amplitude, $K_{\rm LIA}$, is the spectroscopic RV semi-amplitude inferred from the RVS CCFs. The corresponding astrometric quantity, $K_{\rm astro}$, is the semi-amplitude implied by the astrometric photocentre orbit:
\begin{equation}
    K_{\rm astro}
    =
    \frac{2\pi a_{\rm phot}\sin i}{P\sqrt{1-e^2}}\,,
    \label{eq:kastro}
\end{equation}
where $a_{\rm phot}$ is the physical semi-major axis of the photocentre orbit, obtained from the angular astrometric semi-major axis and the parallax, and $P$, $e$, and $i$ are the orbital period, eccentricity, and inclination. 

For a binary in which the companion is dark or contributes little light, the photocentre is close to the visible primary. In this limit, the astrometric and spectroscopic amplitudes trace nearly the same orbit, and one expects $K_{\rm LIA}\simeq K_{\rm astro}$. By contrast, if the secondary contributes a significant fraction of the light, the photocentre is displaced towards the barycentre. This reduces the astrometric photocentre amplitude, while the spectroscopic amplitude of the primary can remain large, and therefore $K_{\rm LIA}>K_{\rm astro}$ is expected. The exact location of a system in the period-amplitude diagram also depends on the primary mass, mass ratio, inclination, and eccentricity. For illustration, the dashed reference line in the $P$--$K_{\rm LIA}$ plane corresponds to the expected primary semi-amplitude for an equal-mass binary with $M_1=1\,M_\odot$, $q=1$, $i=90^\circ$, and $e=0$.

During the initial inspection of the sample, we identified two dominant classes of problematic solutions, illustrated in the top panels of Fig.~\ref{fig:cleaning}. The first consists of an overdensity of sources with $K_{\rm LIA}$ greatly exceeding both $K_{\rm astro}$ and the amplitudes expected for ordinary stellar binaries in the $P$--$K_{\rm LIA}$ diagram. These sources lie well above the $q=1$ reference line in the top-right panel of Fig.~\ref{fig:cleaning}. While genuinely large values of $K_{\rm LIA}$ can occur in some systems, this overdensity was typically associated with low-significance astrometric orbital solutions, poorly constrained or low signal-to-noise ratio (S/N) CCFs, and unstable LIA fits.

The second problematic class shows the opposite behaviour, namely sources with $K_{\rm astro}$ much larger than $K_{\rm LIA}$. Mild cases of $K_{\rm LIA}<K_{\rm astro}$ can arise from measurement uncertainties, or imperfect correspondence between the photocentre and primary-star motion. However, extreme cases of $K_{\rm astro}\gg K_{\rm LIA}$ are difficult to interpret physically, because a large astrometric photocentre orbit should generally be accompanied by a detectable spectroscopic amplitude unless the LIA maximisation failed or the astrometric solution itself is spurious. These two regions motivated the internal quality cuts described below.

\subsection{Internal quality criteria}

We first define a \emph{\emph{quality-cut (QC) sample}}, comprising 826\,655 sources that satisfy
\begin{description}[]
    \item[--] $K_{\rm LIA} > 1~\mathrm{km\,s^{-1}}$,
    \item[--] \texttt{max\_line\_integral} $> 0.04,$
    \item[--] $K_{\rm LIA} / \sigma_{K_{\rm LIA}} > 2$,
    \item[--] $T_{\mathrm{eff}} < 9000$ K.
\end{description}
The field \texttt{max\_line\_integral} contains the mean, over the Monte Carlo samples, of the maximum averaged line integral, $\mathcal{F}_{\max}$. Because $\mathcal{F}$ is averaged over the available epochs, its scale does not increase with the number of RVS transits. Here, $T_{\mathrm{eff}}$ is the effective temperature assigned to the source during the RVS processing.
These cuts were selected empirically during pipeline validation rather than optimised as population-completeness criteria. The lower threshold \(\mathcal{F}_{\max}>0.04\) removes solutions for which the recovered amplitudes are predominantly unstable or noise-driven in the diagnostic \(K_{\rm astro}\)-\(K_{\rm LIA}\) and period-amplitude planes. The \(K_{\rm LIA}>1~\mathrm{km\,s^{-1}}\) and \(K_{\rm LIA}/\sigma_{K_{\rm LIA}}>2\) criteria remove negligible or statistically insignificant amplitudes, while the temperature cut reflects the declining RVS performance for hot stars \citep{Katz23, BlommeHotRV23}. 

From the QC sample, we define three scientifically motivated subsamples:\footnote{For practical catalogue cleaning, we adopted an additional conservative uncertainty floor defined as $\tilde{\sigma}_{K_{\rm LIA}} = \sqrt{\sigma_{K_{\rm LIA}}^{2} + 1^{2}}$.}\\

(i) \textit{Consistent–High-$K_{\rm LIA}$ Sample (CH)}: 
This group retains systems where the spectroscopic semi-amplitude exceeds the astrometric one, but not by an unphysical amount:
\begin{equation}
    K_{\rm LIA} > K_{\rm astro} \quad \text{and} \quad 
    K_{\rm LIA} < K_{\rm astro} + 2\,\tilde{\sigma}_{K_{\rm LIA}}\,,
\end{equation}

(ii) \textit{Consistent-Low-$K_{\rm LIA}$ Sample (CL)}: These are systems where the spectroscopic semi-amplitude lies below the astrometric one but remains compatible within uncertainties:
\begin{equation}
    K_{\rm LIA} \le K_{\rm astro} \quad \text{and} \quad 
    K_{\rm LIA} \ge K_{\rm astro} - 3\,\tilde{\sigma}_{K_{\rm LIA}}\,,
\end{equation}
retaining 
systems where the difference is not statistically significant while removing most unphysical $K_{\rm astro} \gg K_{\rm LIA}$ configurations (e.g.\ mild dilution or measurement uncertainties).\\

(iii) \textit{High-Significance Outlier Sample (HSO)}: This subsample consists of systems with unusually large spectroscopic semi-amplitudes, but that are accompanied by strong CCF detections:
\begin{equation}
    K_{\rm LIA} > K_{\rm astro} + 2\,\tilde{\sigma}_{K_{\rm LIA}}
    \quad \text{and} \quad 
    \texttt{max\_line\_integral} > 0.2\,,
\end{equation}
preserving 
high-confidence sources with large-$K_{\rm LIA}$ systems — potentially interesting high-$q$ or peculiar binaries — provided that their CCFs are unequivocally significant.
The final \emph{validated LIA sample (VLS)} is defined as the union, resulting in a total of 638\,966 sources.

A remaining caveat is that the internally validated sample may still contain some more complex hierarchical systems. In particular, compact hierarchical triples (CHT) can produce cases in which the astrometric orbit and the dominant spectroscopic variability do not correspond to the same physical companion \citep[e.g.][]{BashiTokovinin2024}. In such systems, the RVS spectra may be dominated by the inner spectroscopic binary, while the astrometric motion traces the wider orbit. Since the LIA is designed to find the spectroscopic parameters that best match the adopted astrometric orbit, such configurations can lead to biased or diluted values of $K_{\rm LIA}$ and $\gamma$, even when the CCF signal itself is significant. Similarly, the released LIA catalogue does not classify multi-peaked CCFs. An additional spectral component can only be tested when a corresponding orbital solution is available, allowing a separate LIA search. Otherwise, the reported solution cannot be assigned uniquely to a particular CCF component and should be interpreted with caution. The internal cuts should therefore be regarded as removing the dominant pathological LIA solutions, rather than as a complete classification of all higher order multiple systems.

\begin{figure}
   \centering
   \includegraphics[width=4.3cm]{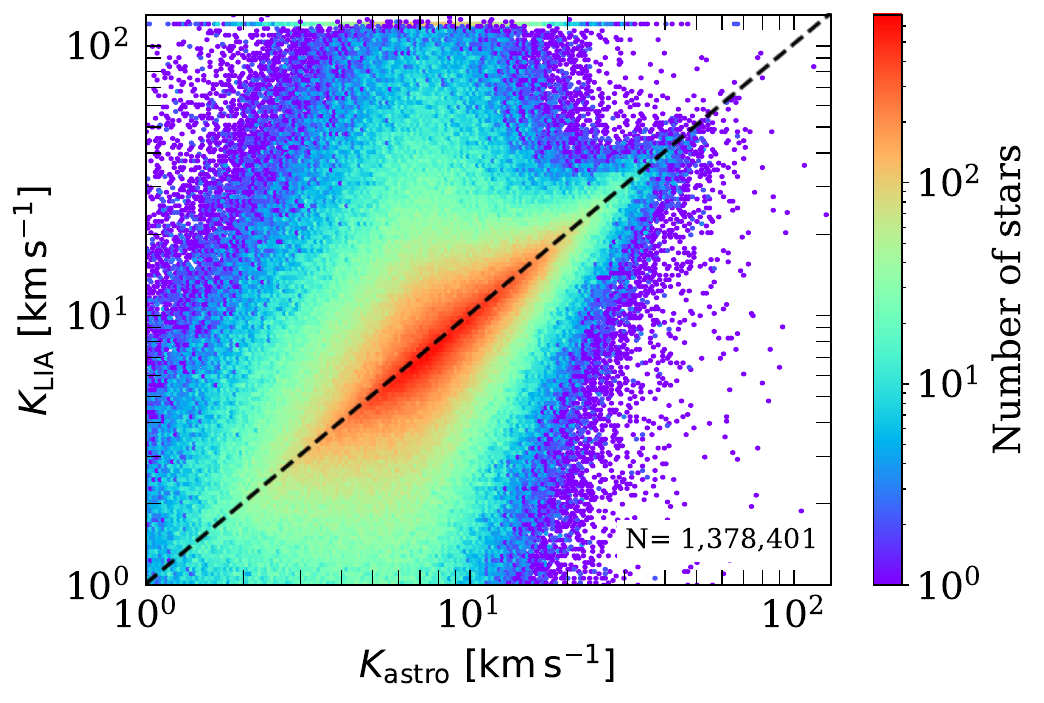}
   \includegraphics[width=4.3cm] {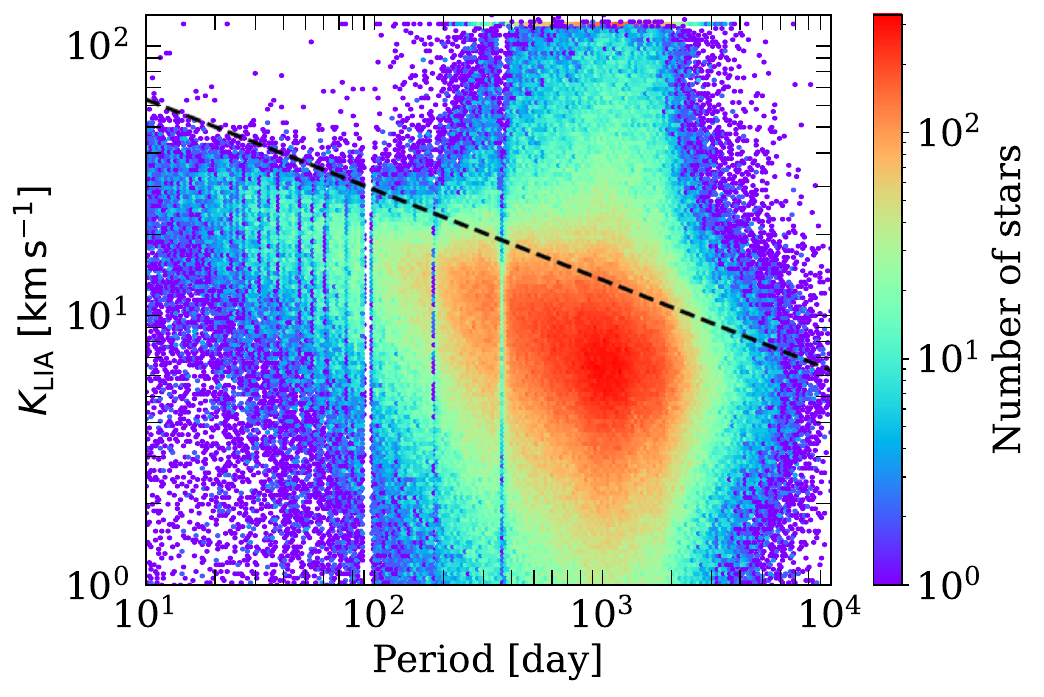}
   \includegraphics[width=4.3cm]{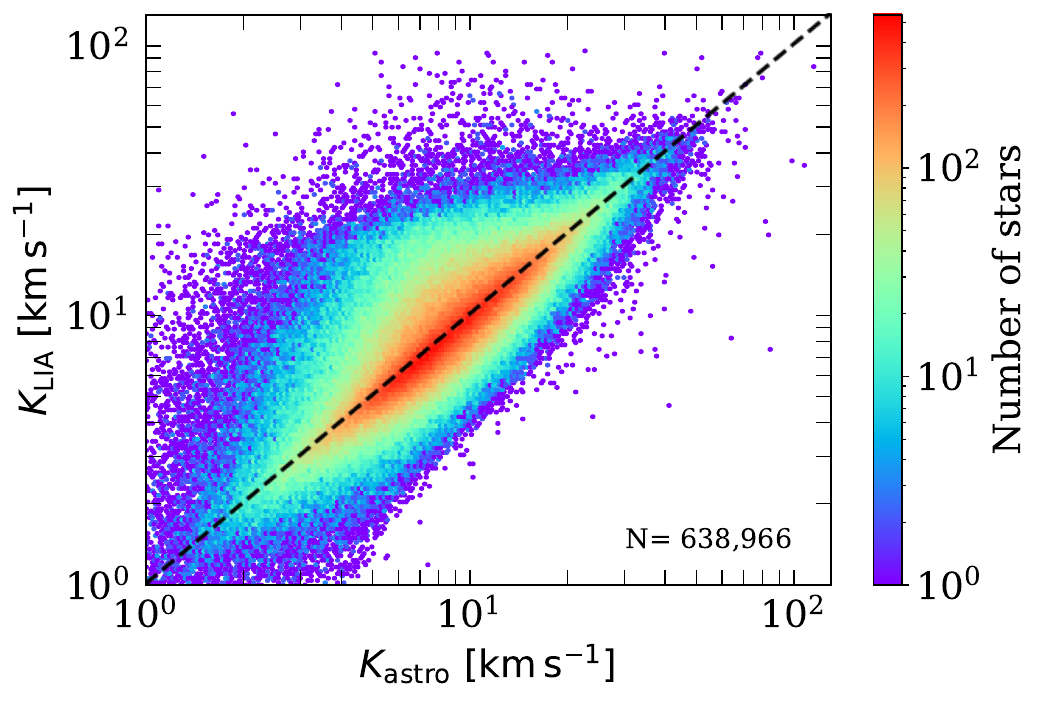}
   \includegraphics[width=4.3cm] {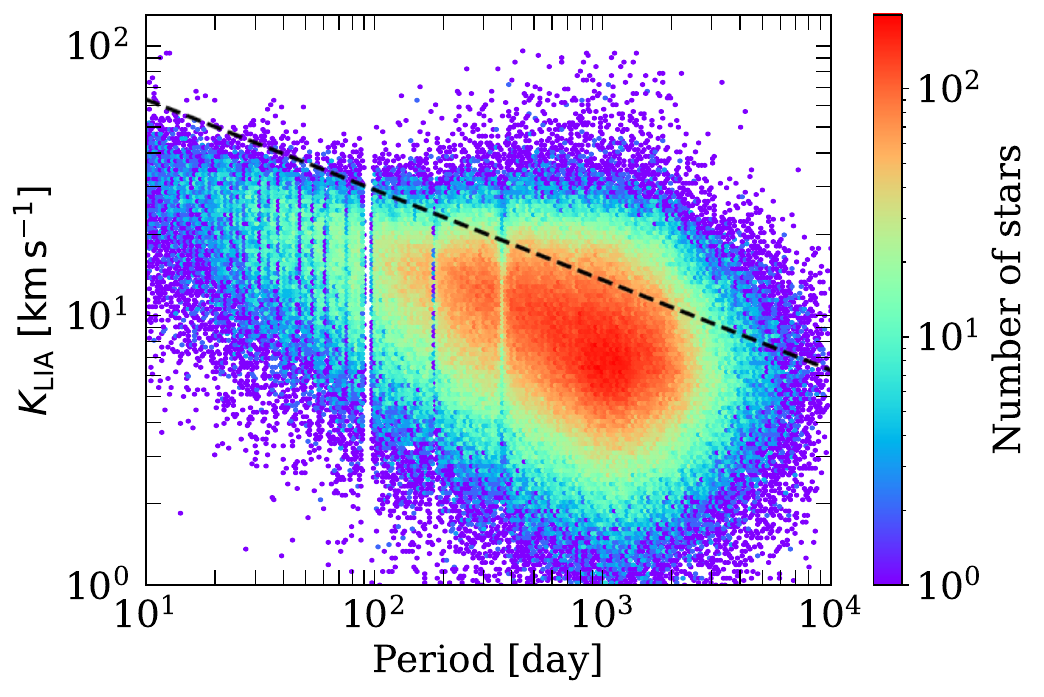}
      \caption{Comparison of the LIA sample before and after the internal quality filtering. \textit{Top left:} Spectroscopic semi-amplitude $K_{\rm LIA}$ versus astrometric semi-amplitude $K_{\rm astro}$ for the working LIA sample. \textit{Top right:} Orbital period versus $K_{\rm LIA}$ for the same sample. \textit{Bottom left:} $K_{\rm LIA}$ versus $K_{\rm astro}$ after applying the internal quality cuts defined in Sect.~\ref{sec:internal_cleaning}. \textit{Bottom right:} Period versus $K_{\rm LIA}$ for the internally filtered sample. See text for further details.
      }
         \label{fig:cleaning}
   \end{figure}

In the bottom panels of Fig.~\ref{fig:cleaning}, we show diagrams of the Period-$K_{\rm LIA}$ and $K_{\rm astro}$-$K_{\rm LIA}$ after cleaning, demonstrating successful removal of pathological cases while retaining physical $K_{\rm astro}$-$K_{\rm LIA}$ relationships with realistic mass-ratio distributions and high-quality solutions across the parameter space. The cleaned sample shows no significant over-density along unphysical regions.

\section{The published LIA catalogue: Content and basic properties}
\label{sec:catalogue_content}

The published \gaia DR4 LIA catalogue contains 638\,966 sources and is provided through the \texttt{rvs\_two\_body\_orbit} table. It corresponds to sources processed in the STAMTA NSS mode \citep{DR4_epochRVS}, that is, candidate astrometric binaries selected from a preliminary NSS orbital run and observed by the RVS in the bright regime (approximately $G_{\rm RVS} \leq 14$). 
The orbital elements reported in this table are those adopted by the LIA during the operational processing and should not necessarily be assumed to be identical to the corresponding final \gaia DR4 NSS solution. Because the LIA catalogue is based on a preliminary NSS orbital run, users wishing to construct a conservative science sample should apply the final-NSS cross-match and orbital-consistency procedure described in Sect.~\ref{sec:LIA_DR4_NSS_Cut}.

For each source, the catalogue includes the LIA-derived systemic velocity,
\texttt{center\_of\_mass\_velocity} ($\gamma$), and the primary spectroscopic semi-amplitude,
\texttt{semi\_amplitude\_primary} ($K_{\rm LIA}$), together with their uncertainties. It also provides the correlation between these two fitted quantities,
\texttt{center\_of\_mass\_vel\_semi\_ampl\_corr}, the average line integral statistic,
\texttt{max\_line\_integral}, and its uncertainty. The number of RVS transits entering the solution is reported through
\texttt{rv\_nb\_combined\_transits}. The catalogue also reports the orbital quantities \texttt{period}, \texttt{t\_periastron}, \texttt{eccentricity}, \texttt{arg\_periastron}, and \texttt{inclination}, together with their uncertainties. These values are the medians and scaled MADs of the accepted Monte Carlo draws generated from the preliminary astrometric solution. They should therefore be regarded as summaries of the
astrometric orbit adopted by LIA, rather than as independent orbital determinations from the RVS data. In particular, they should not necessarily be assumed to coincide with the corresponding orbital parameters in the final \gaia DR4 NSS catalogue.
These quantities are included to make the LIA solution self-contained and to allow users to reproduce the predicted RV curve used in the line integral calculation. The systemic velocity is also propagated to \texttt{all\_source\_rvs} through the field \texttt{radial\_velocity\_sys}. These quantities form the basis both for scientific interpretation and for the construction of more conservative science subsamples.

\section{Recommended reliability cuts via cross-matching with the final \gaia DR4 NSS catalogue}
\label{sec:LIA_DR4_NSS_Cut}

The LIA pipeline relied on a preliminary NSS orbital run and is therefore not fully synchronised with the final published \gaia DR4 \texttt{nss\_two\_body\_orbit} table. Since the LIA-derived values of $K_{\rm LIA}$ and $\gamma$ depend directly on the adopted astrometric orbit, users constructing conservative science samples should
cross-match the published LIA catalogue with the final \gaia DR4 NSS catalogue using \texttt{source\_id}.

For the conservative selection adopted in this work, we only retain sources with a final NSS astrometric solution of type \texttt{Orbital} or \texttt{AstroSpectroSB1}. We did not use \texttt{OrbitalAlternative} or other NSS solution types as confirmation of the preliminary astrometric orbit adopted by LIA. A cross-match of the LIA catalogue with \texttt{OrbitalPoorlyConstrained} yielded zero sources. Of the $638\,966$
published LIA entries, $587\,249$ have an accepted final NSS counterpart, whereas $51\,717$ do not. The latter category does not necessarily imply that a source is absent from the final NSS catalogue --- since some sources are only present under other NSS solution types --- it indicates that no accepted final astrometric solution is available for the conservative comparison performed here.

To quantify this consistency, users may compare the period and eccentricity adopted by LIA, $(P_{\mathrm{LIA}}, e_{\mathrm{LIA}})$, with those of the final published NSS orbit, $(P_{\mathrm{NSS}}, e_{\mathrm{NSS}})$, and require
\begin{equation}
    \frac{|P_{\mathrm{LIA}}-P_{\mathrm{NSS}}|}
         {\sigma_{P,\mathrm{NSS}}} < 3,
    \qquad
    \frac{|e_{\mathrm{LIA}}-e_{\mathrm{NSS}}|}
         {\sigma_{e,\mathrm{NSS}}} < 3.
    \label{eq:per_ecc_consistency}
\end{equation}

The selection of $P$ and $e$ provide comparatively robust measures of the orbital timescale and orbital shape and are sensitive to the most important aliases between the preliminary and final NSS solutions. By contrast, $T_0$ is defined modulo the orbital period and is strongly covariant with $P$, while comparisons of $\omega$ can be affected by component and node conventions and become poorly informative for nearly circular orbits.

Among the $587\,249$ matched sources, $59\,646$ fail at least one of these orbital-consistency requirements, leaving $527\,603$ sources whose LIA-adopted periods and eccentricities are consistent with the accepted final NSS solution. These rejected entries are not necessarily
intrinsically invalid, but their published LIA parameters should not be assumed to describe the final \gaia DR4 astrometric orbit without additional investigation.

For the observable-based analyses presented in this paper, we applied one additional parameter-completeness requirement. We excluded $92$ sources for which the final NSS inclination uncertainty is unavailable, because
this prevents propagation of the uncertainty in $K_{\rm astro}$ and makes the reliability of the inclination-corrected mass function difficult to assess. The resulting analysis sample contains $527\,511$ sources. This additional exclusion is specific to the analyses presented here and is not part of the catalogue-level LIA--NSS
consistency warning.
A machine-readable list of the sources without an accepted final NSS counterpart or failing the orbital-consistency requirements is provided with the \gaia DR4 `known-issues' documentation.

\section{External validation and spectroscopic context of the clean LIA sample}
\label{sec:validation}

\subsection{Composition and magnitude reach of the clean LIA sample}

The conservative clean LIA sample defined in Sect.~\ref{sec:LIA_DR4_NSS_Cut} contains 527\,511 sources whose LIA-adopted orbital periods and eccentricities are consistent with the final \gaia DR4 NSS orbital parameters. This sample can be further divided according to the type of spectroscopic information already available in the \gaia DR4 NSS catalogue.

First, some of these sources have final NSS \texttt{AstroSpectroSB1} solutions, for which Gaia provides a joint astrometric-spectroscopic orbital solution. Second, a subset overlaps with the \gaia DR4 SB1 catalogue, where an independent spectroscopic orbit is available from the RVS processing. Finally, the remaining sources have final NSS astrometric orbital solutions but no independent \gaia DR4 RV-orbital solution. For this last group, LIA provides the only \textit{Gaia}-derived estimate of the spectroscopic semi-amplitude and systemic velocity.

\begin{figure}
\centering

\includegraphics[width=8.5cm]{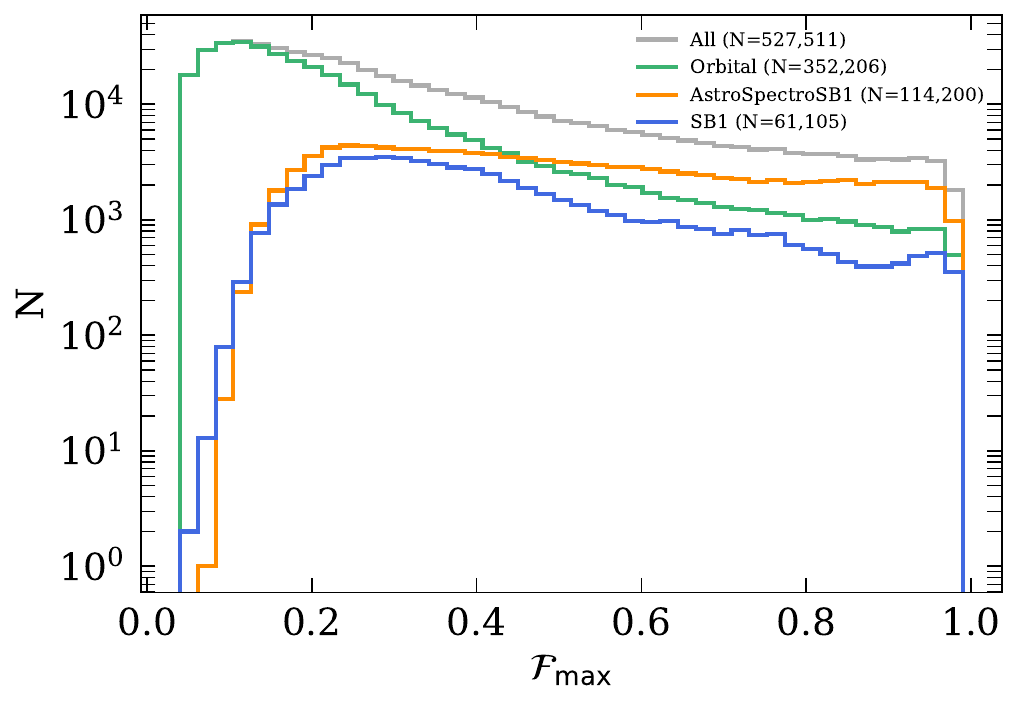}

\caption{Distribution of $\mathcal{F}_{\max}$ (\texttt{max\_line\_integral}) for the conservative clean LIA sample and its division according to the spectroscopic information available in \gaia DR4. The grey histogram shows the full sample. The coloured histograms show sources with astrometric-only NSS orbital solutions, sources with final \texttt{AstroSpectroSB1} solutions, and sources overlapping with the DR4 \texttt{SB1} catalogue but without a joint astrometric-spectroscopic solution. The astrometric-only sources dominate the clean sample and are more concentrated towards low $\mathcal{F}_{\max}$, whereas the subsets with independent spectroscopic orbital solutions are shifted towards stronger line integral values.}

\label{fig:maxlineintegral_by_solution_type}

\end{figure}

Figure~\ref{fig:maxlineintegral_by_solution_type} shows the distribution of $\mathcal{F}_{\max}$ (\texttt{max\_line\_integral}) for the clean sample and the three subsets (see full description of the subsample construction below). The full distribution extends from the adopted threshold of 0.04 to values approaching unity and is strongly weighted towards relatively low values of $\mathcal{F}_{\max}$. This reflects the large number of systems for which LIA extracts spectroscopic information from comparatively weak CCF signatures.

The astrometric-only subset dominates the total sample and is more strongly concentrated towards low $\mathcal{F}_{\max}$ than the subsets with independent spectroscopic orbital solutions. By comparison, the \texttt{SB1} and \texttt{AstroSpectroSB1} distributions are shifted towards higher $\mathcal{F}_{\max}$ values, as expected for systems in which the RVS data are sufficiently informative to support a stand-alone or joint spectroscopic orbital solution. Nevertheless, the distributions overlap substantially, and LIA recovers solutions across a broad range of CCF strengths.

The large astrometric-only subset represents the principal added value of LIA. For these $352\,206$ systems, the \gaia DR4 NSS catalogue provides an astrometric orbit but no independent RV-orbital solution, while LIA supplies the corresponding $K_{\rm LIA}$ and $\gamma$ measurements.

\begin{figure}
\centering

\includegraphics[width=8.5cm]{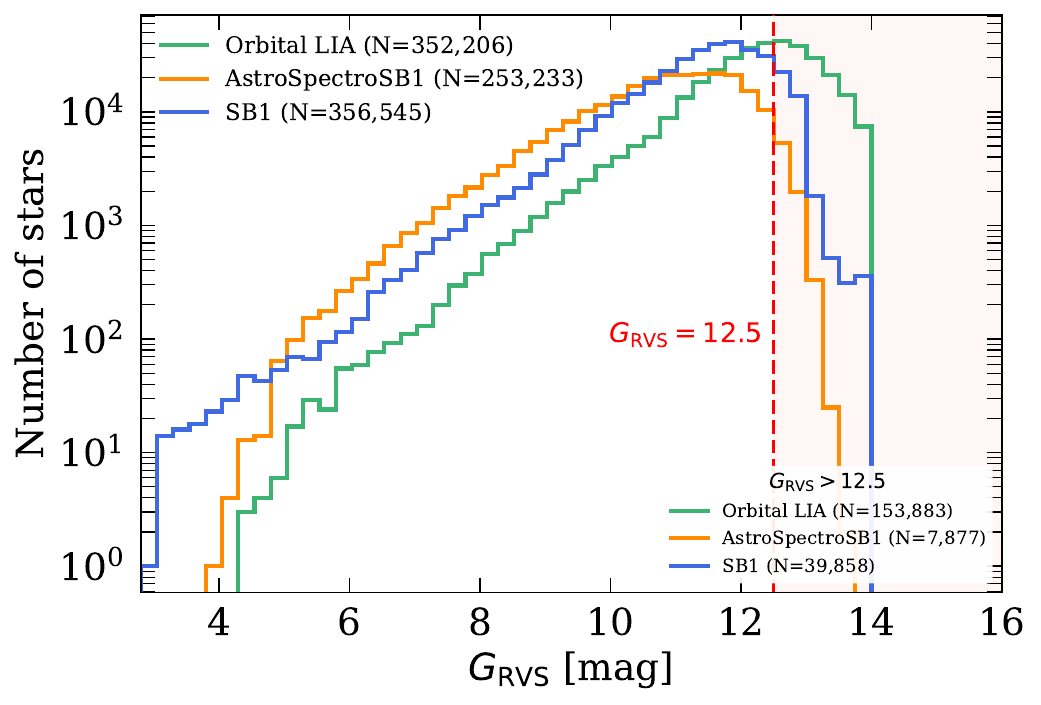}

\caption{Distribution of
\texttt{external\_apparent\_grvs}. The green
histogram shows the astrometric-only sources in the clean LIA sample. The orange and blue histograms show the full \gaia DR4 \texttt{AstroSpectroSB1} and \texttt{SB1} populations, respectively, and are not restricted to sources cross-matched with LIA. The dashed red line marks $G_{\rm RVS}=12.5$; the lower right key gives the number of sources in each population fainter than this limit.}

\label{fig:Grvs_by_solution_type}

\end{figure}

To quantify the magnitude regime in which LIA adds spectroscopic information, Fig.~\ref{fig:Grvs_by_solution_type} compares the distribution of \texttt{external\_apparent\_grvs} (taken from the \texttt{all\_source\_rvs} table)  for the astrometric-only LIA sample with those of the full final DR4 \texttt{SB1} and \texttt{AstroSpectroSB1} populations. Of the $352\,206$ astrometric-only LIA systems, $153\,883$ have $G_{\rm RVS}>12.5$. For comparison, the full DR4 samples contain $39\,858$ \texttt{SB1} and $7\,877$ \texttt{AstroSpectroSB1} solutions above the same limit. Thus, in this faint regime, the astrometric-only LIA sample is approximately 3.2 times larger than the two standard spectroscopic-orbit samples combined. 

\subsection{Validation against \gaia DR4 AstroSpectroSB1 solutions}

A direct validation of the LIA spectroscopic parameters can be performed using sources with \gaia DR4 \texttt{AstroSpectroSB1} solutions. These systems provide an especially useful comparison because their published NSS solutions combine astrometric and spectroscopic information in a joint orbital model, while LIA derives $K_{\rm LIA}$ and $\gamma$ by applying the line integral method to the RVS CCFs at fixed astrometric orbital parameters.

We compared the LIA parameters with the final
\texttt{AstroSpectroSB1} solutions for clean LIA sources whose LIA-adopted and final NSS orbital parameters satisfy the consistency criteria of Eq.~\ref{eq:per_ecc_consistency}. This yielded a validation sample of 114\,200 sources. The magnitude dependence of the residuals for this sample was jointly examined with the \texttt{SB1} comparison in Sect.~\ref{sec:validation_magnitude}.

\subsection{Validation against \gaia DR4 SB1 solutions}
\label{sec:validation_sb1}
A complementary validation can be performed for sources for which \gaia DR4 provides stand-alone RV orbital solutions. We cross-matched the clean LIA catalogue with the final \gaia DR4 NSS \texttt{SB1} catalogue and selected systems whose LIA-adopted and \texttt{SB1}
periods and eccentricities satisfy criteria analogous to
Eq.~\ref{eq:per_ecc_consistency}.

This procedure yielded 43\,434 validation sources from the 61\,105 sources common to the clean LIA and \texttt{SB1} samples. The excluded sources include systems for which the preliminary orbit adopted by LIA differs from the final \texttt{SB1} solution, as well as potentially
more complex systems such as compact hierarchical triples. They are therefore not included in the quantitative comparison below.

\subsection{Magnitude dependence and validation limits}
\label{sec:validation_magnitude}

\begin{figure}
    \centering
    \includegraphics[width=0.5\textwidth]
    {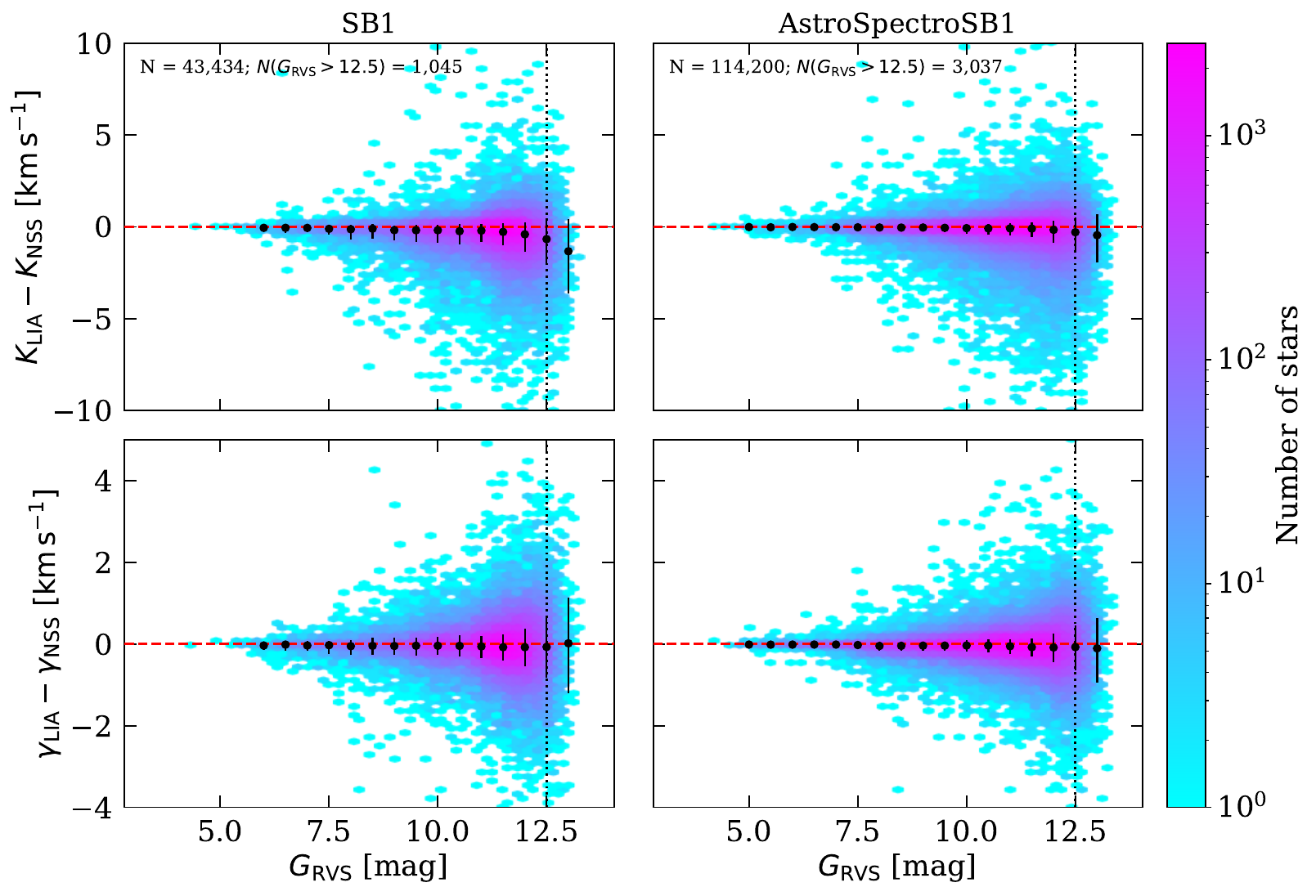}
    \caption{Residuals between the LIA and final Gaia DR4
    spectroscopic parameters as a function of
    \texttt{external\_apparent\_grvs}. The left and right columns show the orbit-consistent \texttt{SB1} and \texttt{AstroSpectroSB1} validation samples, respectively. These are the subsets cross-matched with clean LIA solutions, rather than the full DR4 populations shown in Fig.~\ref{fig:Grvs_by_solution_type}.
    The upper panels show $K_{\rm LIA}-K_{\rm ref}$ and the lower panels show $\gamma_{\rm LIA}-\gamma_{\rm ref}$. The colour scale gives the number of sources. Black points and error bars show the median and 16th--84th percentiles in magnitude bins. The horizontal
    dashed red line marks zero residual and the vertical dotted line marks $G_{\rm RVS}=12.5$.}
    \label{fig:validation_grvs}
\end{figure}

Figure~\ref{fig:validation_grvs} shows the residuals in semi-amplitude and systemic velocity as a function of
\texttt{external\_apparent\_grvs}. The \texttt{SB1} and \texttt{AstroSpectroSB1} comparison samples are shown
separately because their reference orbital solutions are produced by different NSS processing chains.

For both samples, the systemic-velocity residuals remain centred near zero throughout the sampled magnitude range. The semi-amplitude residuals are also generally well centred, although a modest negative trend appears in the faintest bins, particularly in the \texttt{SB1}
comparison. The binned residuals nevertheless remain consistent with zero within their 16th--84th percentile intervals. For $G_{\rm RVS}>12.5$, the median $K_{\rm LIA}-K_{\rm ref}$ residuals are approximately $-0.94~\mathrm{km\,s^{-1}}$ for \texttt{SB1} and
$-0.38~\mathrm{km\,s^{-1}}$ for \texttt{AstroSpectroSB1}, while the median systemic-velocity residual is approximately $-0.07~\mathrm{km\,s^{-1}}$ in both samples.

The orbit-consistent validation samples contain 1\,045 \texttt{SB1} and 3\,037 \texttt{AstroSpectroSB1} sources with $G_{\rm RVS}>12.5$. However, only 104 sources in the combined validation sample are fainter than $G_{\rm RVS}=13$, and none are fainter than 13.5. The direct external validation is therefore statistically well supported to approximately $G_{\rm RVS}\simeq13$.
By contrast, 73\,227 astrometric-only LIA systems are fainter than this limit. No independent Gaia RV-orbit solution is available for these particular sources, and the performance of LIA in this faintest regime is therefore not directly tested by the present comparison.

As a complementary test, we also examined the same residuals as a function of $\mathcal{F}_{\max}$. Their binned medians remain close to zero over most of the line integral range, with only a modest $K_{\rm LIA}-K_{\rm SB1}$ offset in the lowest-$\mathcal{F}_{\max}$
bins. We therefore find no evidence of a strong general dependence of the LIA residuals on line integral strength.

Finally, residuals normalised by the quadrature sum of the quoted LIA and reference uncertainties are centred close to zero and are narrower than a unit normal distribution. For the \texttt{SB1} sample, the standard deviations are \(0.52\) and \(0.37\) for \(K_{\rm LIA}\) and \(\gamma\), respectively, while for the \texttt{AstroSpectroSB1} sample they are \(0.42\) and \(0.30\). This indicates that the combined quoted uncertainties are conservative for these validation subsets.

\begin{figure}
    \centering
    \includegraphics[width=0.5\textwidth]
    {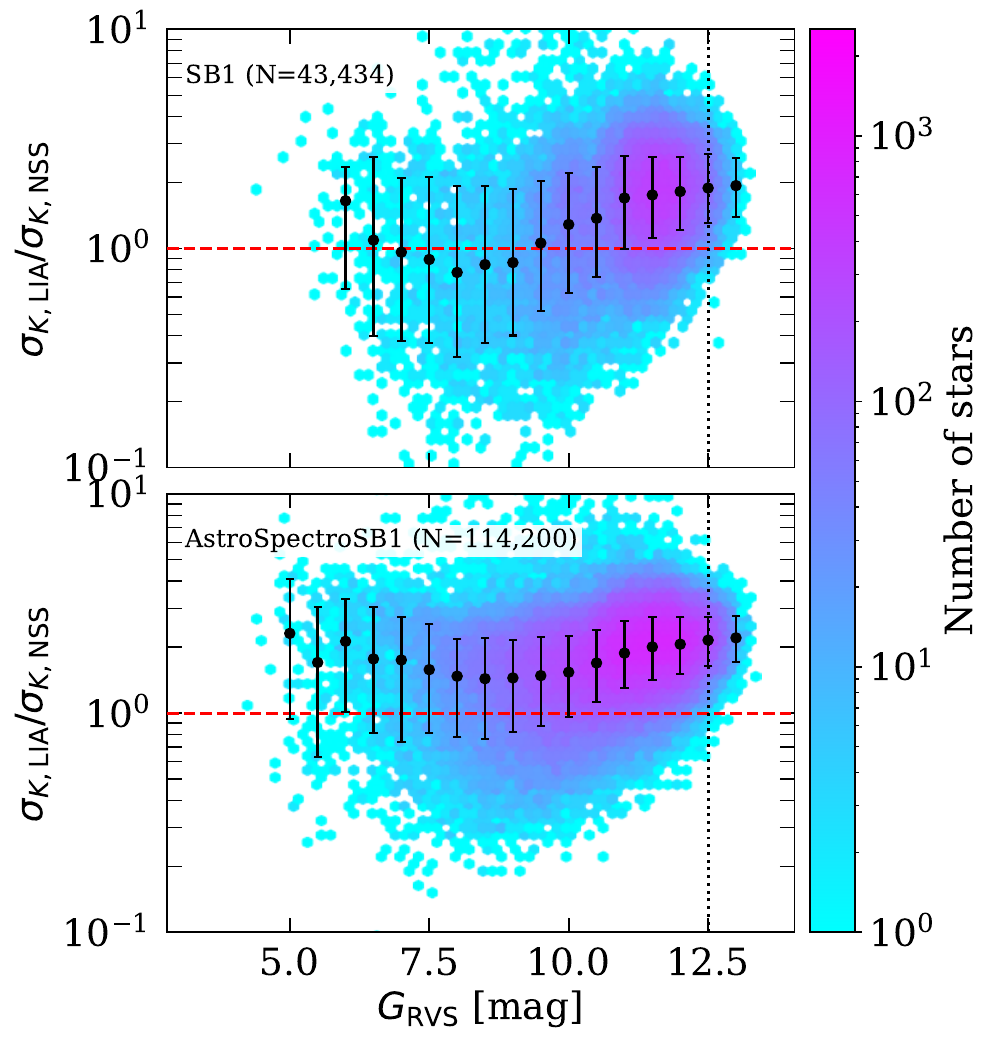}
    \caption{Ratio of the published LIA semi-amplitude uncertainty to the corresponding NSS uncertainty as a function of $G_{\rm RVS}$ for the orbit-consistent \texttt{SB1} (top) and \texttt{AstroSpectroSB1} (bottom) validation samples. The colour-scale shows the number of sources per hexagonal bin. Black points and error bars indicate the median and 16th--84th percentiles in magnitude bins. The dashed red line marks equal uncertainties, while the vertical dotted line indicates $G_{\rm RVS}=12.5$.}
    \label{fig:validation_sigma_k_grvs}
\end{figure}

Figure~\ref{fig:validation_sigma_k_grvs} further compares the published LIA semi-amplitude uncertainty with the corresponding NSS uncertainty. At $G_{\rm RVS}<6$, the median original LIA uncertainty was approximately $0.03~\mathrm{km,s^{-1}}$, while the added empirical $G_{\rm RVS}$-dependent correction \citep{Katz23} increased the published LIA uncertainty to approximately $0.15~\mathrm{km,s^{-1}}$, compared to approximately $0.08~\mathrm{km,s^{-1}}$ for the corresponding NSS solutions. 
Although small in absolute terms, the empirical contribution therefore dominates the uncertainty budget of the brightest sources and largely explains why $\sigma_{K,\mathrm{LIA}}/\sigma_{K,\mathrm{NSS}}$ is close to two. Towards fainter magnitudes, this contribution increases rapidly as the RVS precision declines, producing the observed rise in the uncertainty ratio. For $G_{\rm RVS}>12.5$, its median reaches approximately 1.88 for \texttt{SB1} and 2.17 for \texttt{AstroSpectroSB1}. These results indicate deliberately conservative LIA uncertainty calibration rather than poorer precision of the fitted semi-amplitudes.

\section{Observable subsamples in the clean LIA sample}
\label{sec:LIA_Subsamples}

\subsection{Diagnostics and subsample definition}
\label{sec:subsample_definition}

Beyond the quality-filtered LIA catalogue itself, the combination of astrometric and spectroscopic amplitudes enables a physically motivated classification of binary systems using only quantities available from the present catalogue — without requiring external stellar parameters. We describe such a classification here, 
intended as an illustration of the catalogue's potential rather than a definitive astrophysical taxonomy.

A particularly useful dimensionless diagnostic is the ratio of the spectroscopic to the astrometric semi-amplitude $\mathcal{R}_k \equiv K_{\rm LIA}/ K_{\rm astro}$. If the companion is faint or dark, the photocentre is expected to lie close to the visible primary, so the astrometric and spectroscopic amplitudes trace essentially the same orbit and $\mathcal{R}_k \simeq 1$. By contrast, if the secondary contributes a significant fraction of the light, the photocentre moves towards the system's barycentre, reducing $K_{\rm astro}$, and hence $\mathcal{R}_k>1$ is expected.

Another observable is the spectroscopic mass function,
\begin{equation}
    f(M) =
    \frac{P K_{\rm LIA}^3}{2\pi G}\left(1-e^2\right)^{3/2}
    =
    \frac{M_2^3 \sin^3 i}{(M_1+M_2)^2}\,.
\end{equation}
Given that the inclination is known from the astrometric orbit, we can further define the inclination-corrected quantity
\begin{equation}
    \tilde{f}(\mathcal{M}) \equiv \frac{f(M)}{\sin^3 i}
    =
    \frac{M_2^3}{(M_1+M_2)^2}\,.
\end{equation}
This quantity depends only on observables in the present catalogue and provides a direct ranking of systems by the dynamical scale of the unseen companion mass $M_2$, without requiring an external estimate of $M_1$. In the clean sample considered here, containing 527\,511 sources, the first and 99th percentiles of the inclination-corrected mass-function distribution are
$\tilde{f}(\mathcal{M})_{1\%} = 1.63\times10^{-3}\,M_\odot$
and
    $\tilde{f}(\mathcal{M})_{99\%} = 1.46\,M_\odot$ .

We used the pair $(\mathcal{R}_k,\tilde{f}(\mathcal{M}))$ to define three broad, physically motivated subsamples, the first of which is (i) the \emph{dark high-$\tilde{f}(\mathcal{M})$} sample:
\begin{equation}
    \frac{1}{1.2} < \mathcal{R}_k < 1.2\,,
    \qquad\text{and}\qquad
    \tilde{f}(\mathcal{M}) \geq \tilde{f}(\mathcal{M})_{99\%}\,.
    \label{eq:dormant}
\end{equation}In these systems the astrometric and spectroscopic amplitudes are consistent with a dark or very faint companion, while the dynamical mass scale is unusually large. In the current clean sample, this selection yields $41$ sources. Table~\ref{tab:compact_object_candidates} lists the resulting candidate set, ordered by decreasing $f(M)/\sin^3 i$. The orbital elements in this table are taken from the final NSS solutions, while \(K_{\rm LIA}\), \(\gamma\), and \(\mathcal{F}_{\max}\) are provided by the LIA. The formal uncertainties on \(f(M)\) and \(f(M)/\sin^3 i\) were propagated assuming independent errors and neglecting covariances. Since \(K_{\rm LIA}\) provides the dominant uncertainty contribution, the neglected covariances are expected to have little effect on the quoted values.
This selection is based only on quantities available from the LIA and astrometric-orbit products, and therefore it does not require an external estimate of the primary mass.

\begin{table*}
\centering
\caption{Compact-object-like systems selected from the clean LIA sample, ordered by decreasing \(f(M)/\sin^3 i\).}
\label{tab:compact_object_candidates}
\small
\begin{tabular}{ccccccccc}
\hline\hline
Source ID & $P$  & $e$ & $i$  & $K_{\rm LIA}$  & $\gamma$  & $\mathcal{F}_{\rm max}$ & $f(M)$ & $f(M)/\sin^3 i$ \\
\gaia DR4 & [day] &   & [$^\circ$] & [km\,s$^{-1}$] & [km\,s$^{-1}$]&  & [$M_\odot$] & [$M_\odot$]\\
\hline
4318465066420528000 & 4142.853 & 0.726 & 110.52 & $56.59\pm0.51$ & $-357.10\pm0.55$ & 0.44 & $25.596\pm1.175$ & $31.158\pm1.431$ \\
1857856724589659776 & 1828.483 & 0.480 & 118.46 & $44.85\pm6.78$ & $-33.52\pm6.78$ & 0.07 & $11.393\pm5.174$ & $16.766\pm7.617$ \\
4631221011454900864 & 1901.824 & 0.064 & 120.49 & $33.87\pm7.77$ & $-3.38\pm7.77$ & 0.06 & $7.624\pm5.244$ & $11.916\pm8.197$ \\
2898663433685425024 & 1790.254 & 0.426 & 87.22 & $37.48\pm1.23$ & $-5.65\pm1.23$ & 0.32 & $7.237\pm0.713$ & $7.263\pm0.716$ \\
6905816175086865792 & 1984.437 & 0.340 & 53.14 & $27.37\pm2.48$ & $41.54\pm2.48$ & 0.18 & $3.504\pm0.954$ & $6.842\pm1.862$ \\
5870569352746779008 & 1276.858 & 0.520 & 34.62 & $24.72\pm0.92$ & $-4.29\pm0.92$ & 0.47 & $1.255\pm0.140$ & $6.842\pm0.776$ \\
4373465352415301632 & 185.334 & 0.466 & 125.58 & $61.10\pm10.02$ & $47.17\pm4.48$ & 0.12 & $3.152\pm1.570$ & $5.860\pm2.952$ \\
4104288482014341760 & 546.634 & 0.442 & 144.68 & $29.69\pm1.17$ & $49.48\pm0.70$ & 0.53 & $0.951\pm0.128$ & $4.918\pm1.309$ \\
4235627310590648832 & 925.477 & 0.905 & 110.33 & $83.44\pm26.36$ & $70.92\pm5.79$ & 0.07 & $2.545\pm3.169$ & $3.087\pm3.844$ \\
4101965690653895040 & 2024.463 & 0.195 & 158.20 & $8.46\pm0.62$ & $36.70\pm1.12$ & 0.75 & $0.114\pm0.028$ & $2.231\pm2.145$ \\
5541318740334466432 & 1475.717 & 0.481 & 134.56 & $19.24\pm1.53$ & $71.22\pm1.46$ & 0.33 & $0.781\pm0.191$ & $2.160\pm0.583$ \\
2930514876802398080 & 532.364 & 0.125 & 111.32 & $31.52\pm0.81$ & $68.94\pm0.94$ & 0.95 & $1.704\pm0.134$ & $2.108\pm0.187$ \\
2196217679836158848 & 882.753 & 0.493 & 64.38 & $28.06\pm8.19$ & $-75.94\pm7.67$ & 0.07 & $1.540\pm1.360$ & $2.101\pm1.870$ \\
5260163515365203328 & 1315.460 & 0.265 & 106.98 & $24.02\pm4.69$ & $38.27\pm4.69$ & 0.11 & $1.695\pm0.996$ & $1.937\pm1.140$ \\
2004074312033531264 & 1230.882 & 0.477 & 95.91 & $27.55\pm1.30$ & $-88.10\pm1.36$ & 0.38 & $1.894\pm0.288$ & $1.924\pm0.293$ \\
5849692341356187264 & 1307.013 & 0.140 & 127.33 & $19.38\pm6.53$ & $-53.80\pm6.50$ & 0.08 & $0.967\pm0.977$ & $1.923\pm1.952$ \\
2930206773028155520 & 2890.323 & 0.510 & 48.65 & $15.83\pm0.26$ & $40.47\pm0.77$ & 0.97 & $0.770\pm0.106$ & $1.820\pm0.316$ \\
5350435825181969408 & 1529.556 & 0.594 & 106.16 & $26.85\pm1.91$ & $4.68\pm1.43$ & 0.48 & $1.608\pm0.403$ & $1.814\pm0.456$ \\
5337914621146810240 & 1181.252 & 0.236 & 136.16 & $17.65\pm2.66$ & $13.21\pm2.66$ & 0.17 & $0.603\pm0.273$ & $1.814\pm0.836$ \\
1973486624403776896 & 1037.726 & 0.052 & 37.83 & $15.78\pm1.86$ & $-57.97\pm1.86$ & 0.31 & $0.416\pm0.147$ & $1.803\pm0.762$ \\
563021803932171648 & 674.429 & 0.510 & 101.78 & $30.61\pm8.37$ & $-38.90\pm7.76$ & 0.06 & $1.678\pm1.391$ & $1.789\pm1.483$ \\
5620402729066877568 & 872.341 & 0.645 & 43.39 & $25.24\pm2.51$ & $59.03\pm1.21$ & 0.43 & $0.579\pm0.221$ & $1.786\pm0.756$ \\
5697425472791542528 & 2320.449 & 0.582 & 105.83 & $23.09\pm1.02$ & $80.25\pm1.26$ & 0.46 & $1.586\pm0.260$ & $1.780\pm0.294$ \\
5933205918877758848 & 592.344 & 0.469 & 155.11 & $14.35\pm1.84$ & $-58.67\pm0.49$ & 0.28 & $0.130\pm0.052$ & $1.740\pm1.528$ \\
5870595225631274624 & 115.438 & 0.057 & 42.33 & $35.03\pm0.26$ & $-18.24\pm0.20$ & 0.95 & $0.507\pm0.012$ & $1.660\pm0.135$ \\
190309244973303808 & 645.584 & 0.074 & 129.12 & $22.75\pm3.75$ & $8.00\pm3.33$ & 0.11 & $0.770\pm0.382$ & $1.650\pm0.879$ \\
5865207481299026816 & 1133.135 & 0.859 & 64.29 & $33.49\pm15.06$ & $-59.11\pm4.88$ & 0.11 & $1.179\pm1.718$ & $1.612\pm2.383$ \\
5241780677399802624 & 1742.507 & 0.346 & 50.73 & $16.90\pm0.64$ & $1.37\pm0.38$ & 0.91 & $0.737\pm0.093$ & $1.589\pm0.273$ \\
5965766473876319104 & 738.598 & 0.198 & 47.55 & $20.88\pm0.80$ & $-44.60\pm0.79$ & 0.46 & $0.636\pm0.075$ & $1.584\pm0.221$ \\
4269380530912358016 & 554.157 & 0.267 & 82.27 & $31.00\pm0.76$ & $20.34\pm0.47$ & 0.80 & $1.541\pm0.129$ & $1.584\pm0.133$ \\
2053893497434322048 & 665.830 & 0.089 & 68.30 & $26.62\pm0.19$ & $-6.54\pm0.15$ & 0.97 & $1.269\pm0.032$ & $1.583\pm0.051$ \\
2164618441514735232 & 713.710 & 0.610 & 59.25 & $27.97\pm4.66$ & $-65.97\pm4.41$ & 0.11 & $0.998\pm0.549$ & $1.573\pm0.891$ \\
429264908751546752 & 622.029 & 0.218 & 141.91 & $18.35\pm0.38$ & $-73.59\pm0.27$ & 0.96 & $0.366\pm0.025$ & $1.561\pm0.380$ \\
1969532230836936064 & 946.440 & 0.097 & 97.39 & $25.07\pm5.89$ & $-52.78\pm5.76$ & 0.08 & $1.522\pm1.073$ & $1.560\pm1.100$ \\
5891541540605623296 & 874.622 & 0.230 & 22.68 & $10.08\pm3.50$ & $-76.63\pm3.66$ & 0.16 & $0.088\pm0.091$ & $1.532\pm2.545$ \\
1987635517989019392 & 1248.912 & 0.374 & 82.93 & $25.19\pm2.48$ & $-28.03\pm2.09$ & 0.17 & $1.488\pm0.443$ & $1.523\pm0.453$ \\
5296919570584886016 & 1125.280 & 0.190 & 28.98 & $11.58\pm0.53$ & $24.60\pm0.52$ & 0.75 & $0.173\pm0.024$ & $1.522\pm0.299$ \\
5863413627948836480 & 2130.373 & 0.706 & 33.59 & $14.62\pm2.05$ & $-49.53\pm1.04$ & 0.19 & $0.254\pm0.111$ & $1.501\pm0.789$ \\
4093202690478162816 & 1804.166 & 0.555 & 56.18 & $20.21\pm0.80$ & $-6.91\pm0.49$ & 0.89 & $0.859\pm0.116$ & $1.498\pm0.215$ \\
4061400381769067392 & 618.280 & 0.032 & 88.00 & $28.42\pm0.16$ & $0.79\pm0.29$ & 0.98 & $1.461\pm0.030$ & $1.464\pm0.031$ \\
5547580115460372480 & 1714.929 & 0.288 & 98.81 & $20.31\pm0.88$ & $49.22\pm0.96$ & 0.53 & $1.412\pm0.191$ & $1.463\pm0.198$ \\
\hline
\end{tabular}
\end{table*}

To obtain a first estimate of the actual component masses, we cross-matched the $41$ candidates with the NSS mass catalogue \texttt{nss\_masses}. The \texttt{nss\_masses} table provides component-mass estimates derived using several combinations of orbital and luminosity information, with the adopted method identified by \texttt{combination\_method}. This cross-match provides mass estimates for $36$ of the $41$ LIA compact-object-like candidates. The five remaining candidates have no entries in \texttt{nss\_masses} and were therefore excluded from the mass-based comparison \cite[see also discussion in][]{DR4_BH}.

\begin{figure}
   \centering
      \includegraphics[width=8.5cm]{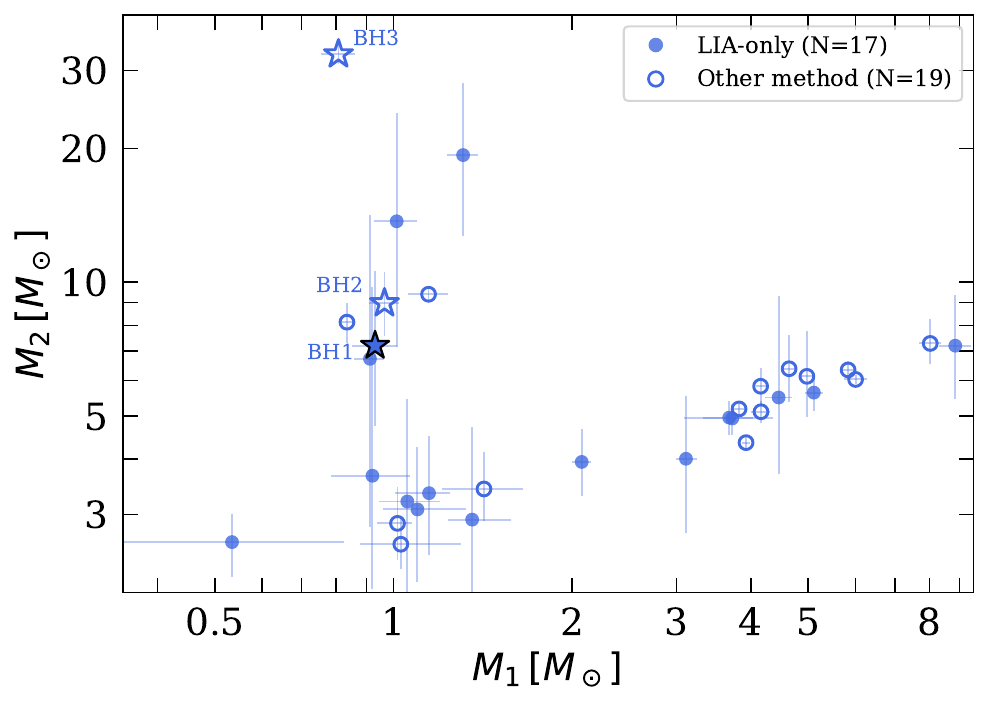}
      \caption{Companion mass, $M_2$, as a function of visible-star mass, $M_1$, for the compact-object-like LIA candidates cross-matched with the NSS mass catalogue \texttt{nss\_masses}. Mass estimates are available for 36 of the 41 candidates defined in subsample (i). The three confirmed dormant BHs, \gaia BH1, \gaia BH2, and \gaia BH3, are clearly evident.}
         \label{fig:compact_object_M1_M2}
   \end{figure}

In Fig.~\ref{fig:compact_object_M1_M2}, we show the inferred companion mass $M_2$ as a function of the visible-star mass, $M_1$. The systems with the largest $\widetilde{f}(M)$ values cluster at high companion mass and low visible-star mass, in the region occupied by the three confirmed dormant BHs, \gaia BH1 \citep[source id 4373465352415301632;][]{BH1}, \gaia BH2 \citep[5870569352746779008;][]{BH2}, and \gaia BH3 \citep[4318465066420528000;][]{BH3}. This supports the physical motivation of the observable selection. The identification and validation of individual compact-object candidates within this sample are addressed
by \citet{DR4_BH}.

As shown in Table~\ref{tab:known_bh_lia}, the LIA-derived
semi-amplitudes and systemic velocities agree closely with the reference spectroscopic solutions. For \gaia BH1 and \gaia BH2, the differences in both quantities are smaller than $0.6$ times the corresponding combined uncertainties. For \gaia BH3, the LIA semi-amplitude is effectively identical to that implied by the
published combined orbit, while the systemic velocities agree within their quoted uncertainties. This agreement is particularly notable for \gaia BH1, whose CCF signal is weak, with $\mathcal{F}_{\max}=0.12$.

\begin{table*}
\caption{Comparison of the LIA spectroscopic parameters with reference solutions for the three confirmed dormant BH systems. All velocities are in $\mathrm{km\,s^{-1}}$.}
\label{tab:known_bh_lia}
\centering
\begin{tabular}{lccccc}
\hline\hline
System &
$K_{\rm LIA}$ &
$K_{\rm ref}$ &
$\gamma_{\rm LIA}$ &
$\gamma_{\rm ref}$ &
Reference \\
\hline
Gaia BH1 &
$61.10\pm10.02$ &
$66.7\pm0.6$ &
$47.17\pm4.48$ &
$46.6\pm0.6$ &
\citet{BH1} \\

Gaia BH2 &
$24.72\pm0.92$ &
$25.23\pm0.04$ &
$-4.29\pm0.92$ &
$-4.22\pm0.13$ &
\citet{BH2} \\

Gaia BH3 &
$56.59\pm0.51$ &
$56.58^{a}$ &
$-357.10\pm0.55$ &
$-357.31\pm0.44$ &
\citet{BH3} \\
\hline
\end{tabular}
\tablefoot{
$^{a}$ Derived from the published combined-orbit values of
$a_1$, $P$, $e$, and $i$.
}
\end{table*}

The remaining compact-object-like candidates may include additional astrophysically interesting systems. In particular, some sources in the lower part of the $f(M)/\sin^3 i$ distribution could be compatible with neutron-star companions, depending on the visible-star mass and on the reliability of the inferred companion mass. Their physical interpretation, however, requires a more detailed treatment of the primary-star properties, the flux-ratio assumptions, and possible systematic uncertainties in both the astrometric and LIA solutions and is therefore beyond the scope of this paper.

%

The second of the three is the (ii) \emph{dark low-$\tilde{f}(\mathcal{M})$} sample:
\begin{equation}
    \frac{1}{1.2} < \mathcal{R}_k < 1.2\,
    \qquad\text{and}\qquad
    \tilde{f}(\mathcal{M}) \leq \tilde{f}(\mathcal{M})_{1\%}\,.
\end{equation}
Here, the same requirement of $K_{\rm LIA} \simeq K_{\rm astro}$ is retained, but the dynamical mass scale is small. In the present clean sample, this selection yields 2\,176 sources. For primary masses of order solar, this regime naturally overlaps with the low-mass stellar companion and brown-dwarf domain \citep[e.g.][]{DR4_BW, DR4_Gaia_Exoplanet}, although we do not attempt to assign precise companion masses here, as this would require independent constraints on $M_1$.

Finally, we have the (iii) \emph{visible high-$\tilde{f}(\mathcal{M})$} sample:
\begin{equation}
    \mathcal{R}_k > 5\,
    \qquad\text{and}\qquad
    \tilde{f}(\mathcal{M}) \geq \tilde{f}(\mathcal{M})_{99\%}\,.
\end{equation}
These systems combine a large dynamical mass scale with a strongly suppressed astrometric amplitude, which is expected when the companion is luminous enough to pull the photocentre towards the barycentre. In the present clean sample, this selection yields 1\,082 sources. This class is likely heterogeneous, containing luminous nearly equal-mass systems as well as more complex configurations.

\subsection{Position in the period--amplitude plane}
\label{sec:observable_period_amplitude}

\begin{figure}
    \centering
       \includegraphics[width=9cm]{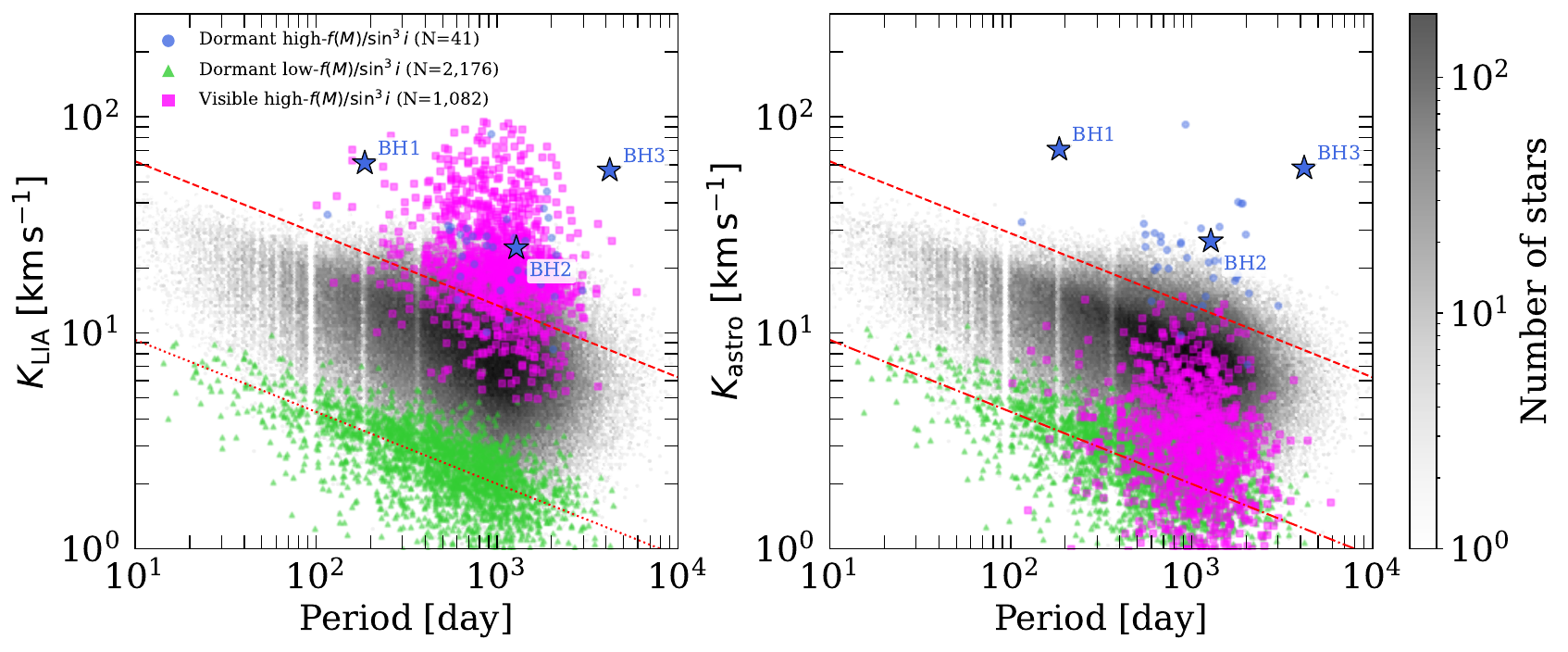}
\caption{Position of the three observable subsamples in the period--semi-amplitude plane. The left and right panels show $K_{\rm LIA}$ and $K_{\rm astro}$, respectively, as functions of orbital period. The dark high-$\tilde{f}(\mathcal{M})$, dark low-$\tilde{f}(\mathcal{M})$, and visible high-$\tilde{f}(\mathcal{M})$ subsamples are represented by blue circles, green triangles, and magenta squares, respectively. The black background shows the density distribution of the conservative clean LIA sample. Red reference tracks for $q=1$ and $q=0.1$, assuming $M_1=1\,M_\odot$, $e=0$, and $i=90^\circ$, are shown for guidance.}
    \label{fig:observable_period_amplitude}
\end{figure}

The three observable subsamples defined in Sect.~\ref{sec:subsample_definition} occupy distinct regions of the period--amplitude planes shown in Fig.~\ref{fig:observable_period_amplitude}.
To interpret the location of the subsamples in orbital-parameter space, it is useful to compare them with the expected spectroscopic and astrometric semi-amplitudes $K_{\rm LIA}$ and $K_{\rm astro}$.
For visual guidance only, we overplot reference tracks corresponding to $M_1=1\,M_\odot$, $i=90^\circ$, and $e=0$, for the cases $q=M_2/M_1=1$ and $q=0.1$. These lines were not used in the formal classification, but they provide an intuitive mapping between the observed amplitudes and characteristic binary configurations.

The dark low-$\tilde{f}(\mathcal{M})$ sample (green triangles) occupies the low-amplitude part of both diagrams and lies preferentially near the $q=0.1$ reference track in the $P$--$K$ plane, as expected for low-mass companions. The dark high-$\tilde{f}(\mathcal{M})$ (blue circles) sample extends to substantially larger amplitudes and remains above the $q=1$ track, which is the characteristic signature of systems where the companion contributes little or no light while still having a large dynamical mass.

By contrast, the visible high-$\tilde{f}(\mathcal{M})$ sample (magenta squares) behaves differently in the two panels. In the $P$--$K_{\rm LIA}$ plane, it occupies the high-amplitude region, often close to or above the $q=1$ reference line. In the $P$--$K_{\rm astro}$ plane, however, the same systems are displaced to systematically smaller astrometric amplitudes. This is the expected behaviour if the secondary is luminous and the photocentre no longer follows the primary star.

The key point is that this entire classification is based only on observables delivered by the present LIA catalogue and the astrometric orbital solution. It therefore provides a self-consistent way to directly identify compact-object candidates, low-mass dark-companion candidates, and luminous high-mass-ratio systems from the \gaia DR4 pipeline products, while deferring detailed stellar-mass determination and spectroscopic classification to future follow-up work.

\section{Conclusions}
\label{sec:conclusions}

We present the LIA, an algorithm that derives spectroscopic orbital parameters for \gaia astrometric binaries by evaluating how well trial RV curves reproduce the observed cross-correlation functions. By fixing the astrometric orbital elements and only optimising the two spectroscopic linear parameters --- that is, the semi-amplitude, $K_{\rm LIA}$, and the systemic velocity, $\gamma$ --- LIA reduces the problem to a low-dimensional and computationally efficient search. This makes it possible to recover spectroscopic information even in cases where the RVS signal is too weak for conventional RV-based orbital fitting.

Applied to an early \gaia DR4 processing chain and using a preliminary astrometric-orbit sample \citep{BH3}, the LIA processing produced solutions for more than 1.3 million sources. After the internal plausibility and quality cuts described in Sect.~\ref{sec:internal_cleaning}, the published LIA catalogue contains 638\,966 entries. A further cross-match with the final \gaia DR4 \texttt{nss\_two\_body\_orbit} table yields a conservative clean sample of 527\,511 systems whose LIA-adopted orbital periods and eccentricities are consistent with the final NSS astrometric solutions. The comparison with independent \gaia DR4 spectroscopic solutions shows that LIA remains well calibrated to approximately $G_{\rm RVS}=13$. The astrometric-only LIA sample extends to $G_{\rm RVS}\simeq14$, where no direct source-by-source validation
against Gaia RV-orbit solutions is available. In addition, the recovery of the three known dormant BH systems shows that the method remains effective even for dark companions and, in some cases, at particularly low CCF contrast.

The published LIA catalogue is neither complete nor population representative of the final \gaia DR4 astrometric-binary sample. Its selection reflects the preliminary NSS input catalogue available to the LIA processing, the availability of RVS observations, the \(T_{\rm eff}<9000~\mathrm{K}\) limit, and the internal LIA quality criteria. Consequently, raw LIA catalogue counts should not be used directly to infer binary occurrence rates or population fractions without modelling these selection effects.

Nonetheless, the resulting catalogue substantially expands the population of \gaia binaries with spectroscopic characterisation. In particular, it provides spectroscopic semi-amplitudes and systemic velocities for a large set of astrometric binaries for which such information was previously unavailable, thereby opening the door to kinematic, demographic, and astrophysical studies on an unprecedented scale. The combination of $K_{\rm LIA}$, $K_{\rm astro}$, and the inclination-corrected mass function further allows the construction of physically motivated subsamples directly from the catalogue products, including candidates for dark, massive companions (e.g. BHs, neutron stars, and white dwarfs), low-mass dark companions (brown dwarfs and high-mass planets), and luminous, high-mass-ratio binaries.

Looking ahead, the LIA can be naturally extended to future \gaia releases, where longer baselines, improved astrometric solutions, and additional RVS transits should further improve the precision of the derived spectroscopic parameters and increase the size of the validated sample. More broadly, the same framework may be applicable to other multi-epoch spectroscopic surveys in which external orbital information is available, making the LIA a general tool for extracting spectroscopic constraints from low-S/N time-series spectroscopy.

\begin{acknowledgements}
We are deeply appreciative of the constructive feedback provided by the anonymous reviewer, which has significantly improved the quality of this manuscript.
This work presents results from the European Space Agency (ESA) space mission {\it Gaia}. {\it Gaia} data are being processed by the {\it Gaia} Data Processing and Analysis Consortium (DPAC). Funding for the DPAC is provided by national institutions, in particular the institutions participating in the {\it Gaia} Multilateral Agreement (MLA). The {\it Gaia} mission website is \url{https://www.cosmos.esa.int/gaia}. The {\it Gaia} archive website is \url{https://archives.esac.esa.int/gaia}
We refer to \citet{DR4_main} for the full list of acknowledgements.
This research made use of \textsc{Python} \citep{VanRossum2009},
\textsc{NumPy} \citep{Harris2020}, and
\textsc{Matplotlib} \citep{Hunter2007}. This research also made use of TOPCAT \citep{Taylor2005}, an interactive
graphical viewer and editor for tabular data.
\end{acknowledgements}

\bibliographystyle{aa}
\bibliography{ref} 

\FloatBarrier
\clearpage

\end{document}